\documentclass[sigconf,nonacm]{acmart}
\AtBeginDocument{%
  }

\usepackage{pifont}
\usepackage[table]{xcolor}
\usepackage{multirow}
\usepackage{booktabs}
\usepackage{graphicx}
\usepackage{makecell}
\usepackage{adjustbox}
\usepackage{mdframed}
\usepackage{placeins}
\usepackage{enumitem}
\usepackage{hyperref}

\begin{document}

\title{W3$^{\alpha}$: A News-to-Alpha Benchmark for Utility-Driven Web3 Recommendation and Trading Backtesting}

% \author{
% Jining Luan$^{1}$, Hongji Li$^{1}$, Boyi Zhang$^{2}$, Zihao Rao$^{1}$,
% Xinyu Fang$^{1}$, Hao Zeng$^{3}$,\\[-1mm]
% Ersheng Ni$^{4}$, Hanwen Du$^{5}$, Yongxin Ni$^{6}$, Youhua Li$^{3}$
% }

% \affiliation{
% \institution{
% $^{1}$CoinMeta \quad
% $^{2}$University of Chinese Academy of Sciences \quad
% $^{3}$City University of Hong Kong \\[-1mm]
% $^{4}$The University of Queensland \quad
% $^{5}$The Ohio State University \quad
% $^{6}$National University of Singapore
% }
% \country{}
% }
\author{
Jining Luan$^{1,*}$, Hongji Li$^{1,*}$, Boyi Zhang$^{2,*}$, Zihao Rao$^{1}$,
Xinyu Fang$^{1}$, Hao Zeng$^{3}$,\\[1.5mm]
Ersheng Ni$^{4}$, Hanwen Du$^{5}$, Yongxin Ni$^{6}$, Youhua Li$^{3,\dagger}$
}

\affiliation{
\institution{
$^{1}$CoinMeta \quad
$^{2}$University of Chinese Academy of Sciences \quad
$^{3}$City University of Hong Kong \\[0.5mm]
$^{4}$The University of Queensland \quad
$^{5}$The Ohio State University \quad
$^{6}$National University of Singapore \\[1.5mm]
{\small
$^{*}$These authors contributed equally.
\quad
$^{\dagger}$Corresponding author.
}
}
\country{}
}

\renewcommand{\shortauthors}{Luan et al.}

\begin{abstract}
Recommender systems have become an integral part of modern news platforms and have traditionally been optimized for engagement metrics such as click-through rate (e.g., Microsoft News and Toutiao). As news recommendation extends to specialized domains such as Web3, where information is highly time-sensitive and decision-oriented, ranking quality alone provides an incomplete view of recommendation value, motivating complementary evaluation of downstream economic utility.To address this gap, we introduce \textbf{W3$^{\alpha}$}, a News-to-Alpha benchmark built from an industrial Web3 information platform. It spans four years of manually curated news and diverse user interactions, with millisecond-resolution timestamps aligned with market data. Beyond standard recommendation benchmarking, W3$^{\alpha}$ provides a quantitative trading evaluation protocol that converts recommended news into structured sentiment context and measures downstream utility under unified execution constraints and market frictions.We evaluate W3$^{\alpha}$ with diverse recommendation models and controlled backtests, covering both ranking quality and downstream trading utility. Results show that backtesting complements ranking metrics by revealing return and risk patterns across market conditions and sentiment consistency. Our code and data are released at \href{https://github.com/Decilix-Intelligence/web3-alpha}{\textcolor{blue}{W3$^{\alpha}$}}.
\end{abstract}



\maketitle

\section{Introduction}

\begin{figure}[t!]
\centering
\includegraphics[width=0.48\textwidth]{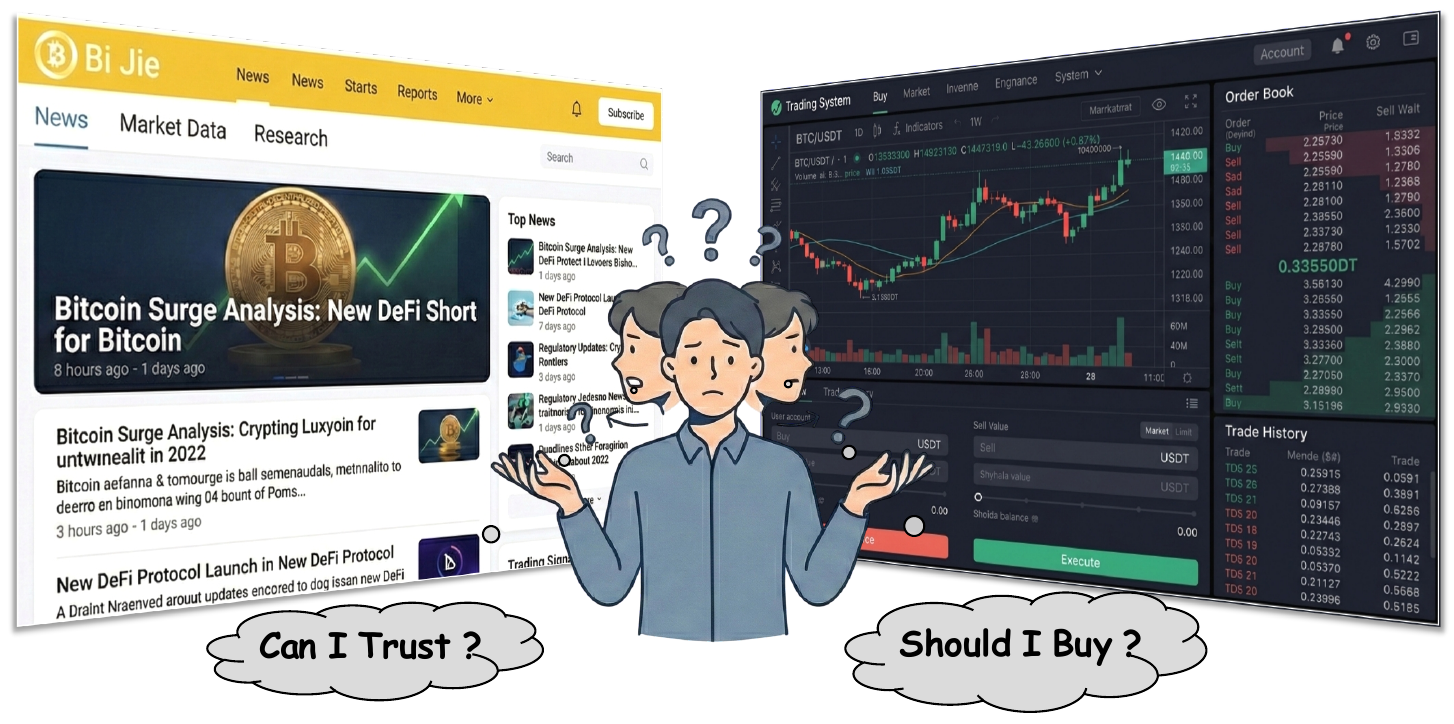}
\caption{\textbf{News-to-Alpha workflow in Web3.}
Recommended news supports both information assessment (``Can I trust?'') and subsequent trading decisions (``Should I buy?'').}
\label{fig:motivation}
\end{figure}

News recommender systems have become an integral part of modern news platforms, where models are typically optimized for engagement metrics such as click-through rate~\cite{wu2020mind,wu2019nrms,kruse2024eb}. This evaluation paradigm works well for general news consumption, but becomes incomplete in specialized domains such as Web3, where information is highly time-sensitive and closely tied to financial decisions. Recommended news can influence not only what users read, but also how they act on subsequent market opportunities. As illustrated in Figure~\ref{fig:motivation}, ranking quality remains essential for measuring recommendation relevance, while the downstream economic utility of recommended information forms an additional dimension of evaluation.

Existing benchmarks cover these two dimensions separately. General news datasets such as MIND~\cite{wu2020mind}, Adressa~\cite{gulla2017adressa}, and EB-NeRD~\cite{kruse2024eb} provide personalized interaction histories for ranking evaluation, but do not connect recommended information with market outcomes. Financial datasets such as StockNet~\cite{xu2018stock}, FNSPID~\cite{dong2024fnspid}, Two Sigma~\cite{sigma2020using}, and PulseReddit~\cite{han2025pulsereddit} align textual information with market data, but lack personalized news exposure histories. This separation leaves recommendation quality and downstream financial utility difficult to study within a unified setting.

To bridge this gap, we introduce \textbf{W3$^{\alpha}$}, a News-to-Alpha benchmark built from an industrial Web3 information platform (CoinMeta)\footnote{Bijie serves as the Chinese regional platform for CoinMeta. \url{https://m.528btc.com/}, aggregating global Web3 information from mainstream media, social networks, and decentralized communities}.
W3$^{\alpha}$ spans four years of manually curated news and diverse user interactions, with millisecond-resolution timestamps aligned with market data. Beyond standard recommendation benchmarking, it provides a quantitative trading evaluation protocol that converts recommended news into structured sentiment context and measures downstream utility under unified execution constraints and market frictions. This design places recommendation quality and downstream decision utility within the same benchmark. We evaluate W3$^{\alpha}$ with representative general, news-specific, and LLM-based recommenders, together with controlled trading backtests. The recommendation experiments characterize ranking performance across different modeling paradigms, while the downstream evaluation reveals return and risk patterns across market conditions and sentiment consistency. Further analyses examine the relationship between sentiment dispersion and outcome stability, as well as portfolio breadth under a controlled stress-test setting.

\begin{table*}[t]
\centering
\caption{
Comparison of W3$^{\alpha}$ with existing datasets. 
News recommendation datasets provide user-level exposure logs but do not link content exposure to market outcomes. 
Financial market datasets contain price information but do not capture personalized exposure histories.
W3$^{\alpha}$ combines user interactions with temporally aligned market data in downstream evaluation under execution frictions.
}
\label{tab:dataset_comparison}
\resizebox{\textwidth}{!}{
\begin{tabular}{c|l|c|c|c|c|c}
\toprule
\textbf{Category} & \textbf{Dataset} & \textbf{Domain} & \textbf{User History} & \textbf{Market Data} & \textbf{Trading Backtesting} & \textbf{Evaluation} \\
\midrule

\multirow{5}{*}{\textbf{\shortstack{News\\Recommendation}}} 
& \textbf{MIND} ~\cite{wu2020mind} & General News & \textcolor{teal}{\ding{51}} & \textcolor{red}{\ding{55}} & \textcolor{red}{\ding{55}} & Ranking \\
& \textbf{Adressa} ~\cite{gulla2017adressa} & General News & \textcolor{teal}{\ding{51}} & \textcolor{red}{\ding{55}} & \textcolor{red}{\ding{55}} & Ranking \\
& \textbf{Globo} ~\cite{de2018news} & General News & \textcolor{teal}{\ding{51}} & \textcolor{red}{\ding{55}} & \textcolor{red}{\ding{55}} & Ranking \\
& \textbf{EB-NeRD} ~\cite{kruse2024eb} & General News & \textcolor{teal}{\ding{51}} & \textcolor{red}{\ding{55}} & \textcolor{red}{\ding{55}} & Ranking \\
& \textbf{NPR Rec} ~\cite{lucas2023npr} & General News & \textcolor{teal}{\ding{51}} & \textcolor{red}{\ding{55}} & \textcolor{red}{\ding{55}} & Ranking \\
\midrule

\multirow{4}{*}{\textbf{\shortstack{Financial Asset\\Recommendation}}} 
& \textbf{StockNet} ~\cite{xu2018stock} & Stocks & \textcolor{red}{\ding{55}} & \textcolor{teal}{\ding{51}} & \textcolor{red}{\ding{55}} & Price Prediction \\
& \textbf{FNSPID} ~\cite{dong2024fnspid} & Stocks & \textcolor{red}{\ding{55}} & \textcolor{teal}{\ding{51}} & \textcolor{red}{\ding{55}} & Price Prediction \\
& \textbf{Two Sigma}\footnotemark  & Stocks & \textcolor{red}{\ding{55}} & \textcolor{teal}{\ding{51}} & \textcolor{teal}{\ding{51}} & Financial Utility \\
& \textbf{PulseReddit} ~\cite{han2025pulsereddit} & Web3 & \textcolor{red}{\ding{55}} & \textcolor{teal}{\ding{51}} & \textcolor{teal}{\ding{51}} & Financial Utility \\
\midrule
\textbf{Proposed} & \textbf{W3$^{\alpha}$} & \makecell{\textbf{Web3 News} \\ \textbf{+} \\ \textbf{Crypto Assets}}
& \textbf{\textcolor{teal}{\ding{51}}} & \textbf{\textcolor{teal}{\ding{51}}} & \textbf{\textcolor{teal}{\ding{51}}} & \makecell[c]{\textbf{Ranking} \\ \textbf{+} \\ \textbf{Financial Utility}} \\
\bottomrule
\end{tabular}}
\raggedright%
\small%
\end{table*}

Our contributions are summarized as follows:

\begin{itemize}[leftmargin=*,nosep]
    \item We present \textbf{W3$^{\alpha}$}, which, to the best of our knowledge, is the first benchmark to systematically connect Web3 news recommendation with downstream trading utility, spanning four years of manually curated news, diverse user interactions, and high-resolution temporal information.
    
    \item  Beyond standard recommendation benchmarking, W3$^{\alpha}$ provides a reproducible quantitative trading evaluation protocol for measuring downstream utility under unified execution constraints and market frictions.
    
    \item We benchmark diverse recommendation models and characterize downstream utility across horizons, market regimes, sentiment-dispersion conditions, and a controlled asset-universe stress tests, providing complementary views of recommendation quality and decision utility. 
\end{itemize}

\section{Related Work}

\vspace{-0.05in}%
\subsection{News Recommendation}

Neural news recommendation has evolved from CNN and RNN encoders that capture semantics in titles and abstracts~\cite{okura2017embedding, khattar2019wean} to attention-based matching. NRMS uses multi-head self-attention to encode news and aggregate user interests from histories~\cite{wu2019nrms}, while NAML uses attention over multiple content views to align signals with user preferences~\cite{ge2020graph}. PLM-based encoders (BERT/RoBERTa) initialize news representations to improve semantic understanding via transfer learning~\cite{devlin2019bert, liu2019roberta, li2026bridging, zhuang2025frequency, yuan2023go}. To bridge the semantic gap between user behavior and news content, DKN injects KG into attention to ground news semantics~\cite{wang2018dkn}, and GNN-based methods model user--news--topic structures to capture dependencies and interests beyond clicks~\cite{hu2020graph, ge2020graph}. LSTUR models dynamics by capturing long-term and short-term user preferences~\cite{an2019neural}. Contrastive learning further improves robustness under sparse and noisy feedback by pulling related interaction patterns closer while separating negatives~\cite{liu2023perconet, chen2024pp4rnr}. More recently, LLMs have been explored for zero-shot recommendation, prompt-based interest modeling, and explanation generation, extending news recommendation toward stronger semantic reasoning and more flexible user modeling~\cite{ni2025content, liu2023chatgpt, zhang2023recommendation, li2023gpt4rec, geng2022recommendation, yuan2025solar, zhuang2025bridging}. Overall, this line of research has progressively shifted from modeling surface-level interaction patterns toward richer representations of news semantics, user interests, and contextual dependencies.

As summarized in Table~\ref{tab:dataset_comparison}, existing news datasets such as MIND, Adressa, and Globo, together with large-scale benchmarks such as EB-NeRD and NPR Rec, provide user-level exposure and interaction logs for evaluating personalized ranking~\cite{wu2020mind, gulla2017adressa, de2018news, kruse2024eb, lucas2023npr}. However, their evaluation remains centered on recommendation-side metrics, such as ranking accuracy and user engagement, without directly measuring the downstream decision utility of the recommended information.

\subsection{Financial Asset Recommendation}
Financial Asset Recommendation (FAR) evolved from handcrafted indicators to predict returns ~\cite{yang2018practical} toward decision-making systems that incorporate investor objectives and risk preferences ~\cite{alsabah2021robo, scherer2025drives}. As unstructured information grows, many works integrate diverse semantics into FAR ~\cite{sanz2024far}. Benchmarks such as StockNet ~\cite{xu2018stock} and FNSPID ~\cite{dong2024fnspid} build architectures that couple news with market dynamics, including attention-based temporal models ~\cite{liu2017attention, nie2022time, jin2023time} and graph-based designs ~\cite{feng2019temporal}. In Web3, asset construction and selection models account for cross-token correlations and volatility regimes to support portfolio-aware selection beyond single-asset prediction ~\cite{jing2023network, jing2025optimising, qin2024earnhft}.
As shown in Table~\ref{tab:dataset_comparison}, financial datasets align text with prices and returns but assume universal information streams without personalized exposure. Two Sigma and PulseReddit provide market-linked text but still lack user-level histories and trading constraints ~\cite{xu2018stock, dong2024fnspid, sigma2020using, han2025pulsereddit}.

\section{W3$^{\alpha}$ Benchmark}

\subsection{Problem Definition}

\subsubsection{News Recommendation}
Let $\mathcal{U} = \{u_1, u_2, \dots, u_M\}$ denote the set of $M$ users (investors). At any time step $t$, a stream of candidate news articles arrives, denoted as $\mathcal{N}_t = \{n_1, n_2, \dots, n_L\}$. Each news item $n_j$ contains textual content (headline and body) and metadata (timestamp). The goal of the news recommendation module is to generate a ranked list $\mathcal{R}_{u,t}$ of size $K$ for a specific user $u$ at time $t$. The model estimates the probability $\hat{y}_{u,j}$ that user $u$ will interact with news $n_j$ based on their historical interests $H_u$:
\begin{equation}
    \hat{y}_{u,j} = f_{\theta}(H_u, n_j)
\end{equation}
where $f_{\theta}$ is a neural network parameterized by $\theta$. The traditional objective minimizes the difference between $\hat{y}_{u,j}$ and the ground-truth click label $y_{u,j} \in \{0, 1\}$.

\subsubsection{Quantitative Trading}
The final stage evaluates the economic utility of the recommendation. We model the trading process as a sequence of decisions made at discrete time steps $t \in \{1, \dots, T\}$.
Let $P_{t, k}$ be the price of asset $a_k$ at time $t$. Based on the recommended news list $\mathcal{R}_{u,t}$, a trading strategy $\pi$ determines an action for the associated assets. The action space is defined as:
\begin{equation}
    action_{t, k} \in \{\texttt{Long}, \texttt{Short}, \texttt{Hold}\}
\end{equation}
For a chosen action, the strategy executes a trade with quantity $q_{t,k}$. The system's performance is measured by the evolution of the user's total equity (portfolio value) $E_t$. The equity update is defined as:
\begin{equation}
    E_{t+1} = E_t + \sum_{k \in \mathcal{R}_{u,t}} \left( q_{t,k} \cdot (P_{t+1, k} - P_{t, k}) \right) - C_t
\end{equation}
where $C_t$ represents transaction costs. In W3$^{\alpha}$, ranking metrics evaluate recommendation quality, while the resulting equity curve $E_t$ provides a complementary view of downstream decision utility under the trading protocol.

\begin{figure*}[t] 
    \centering
    \includegraphics[width=\textwidth]{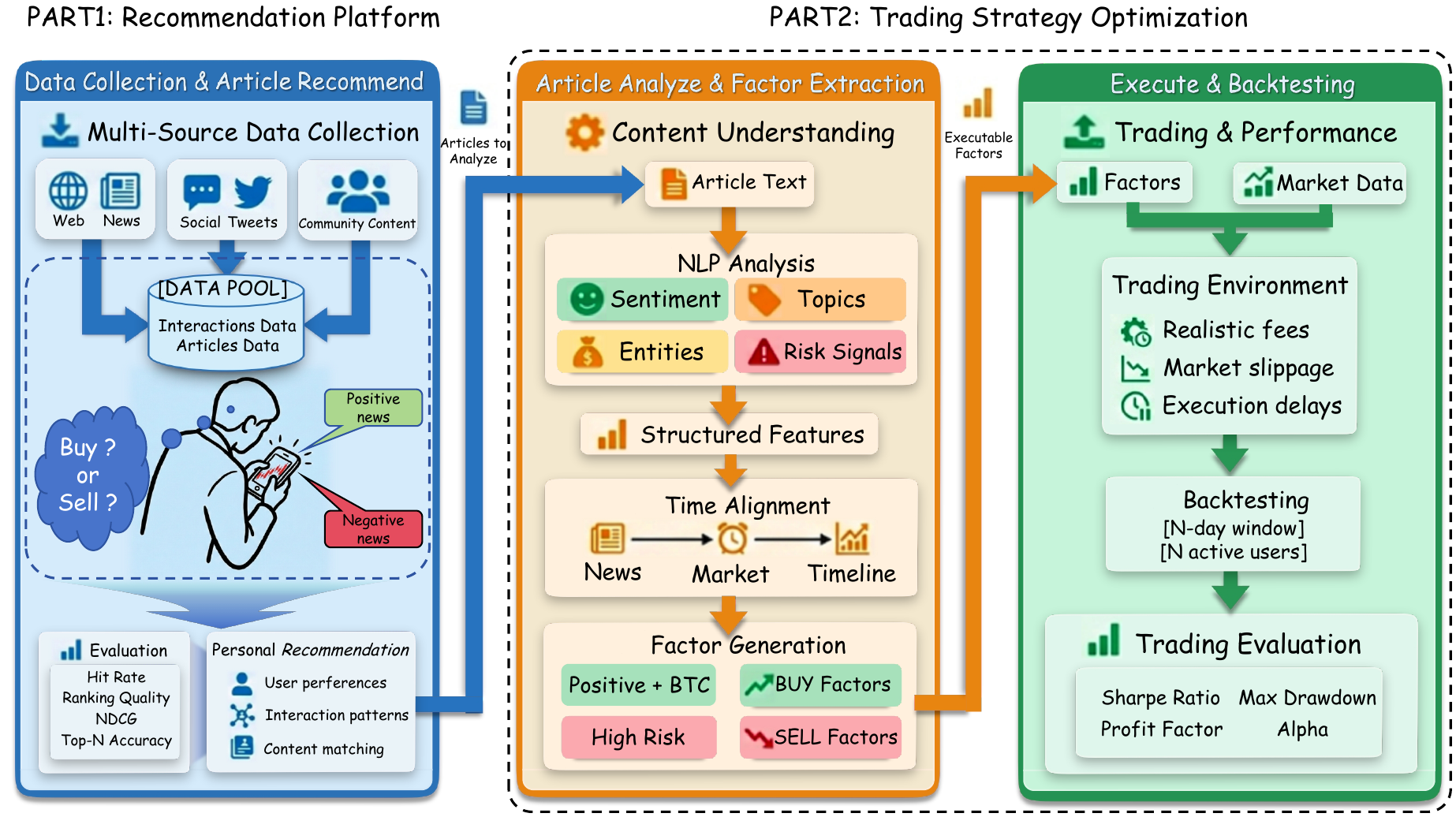} 
    \vspace{-10pt}
    \caption{\textbf{The W3$^{\alpha}$ framework.} The benchmark contains two connected parts: (1) a recommendation component that ranks multi-source Web3 news for users, and (2) a trading utility evaluation component that converts recommended content into standardized sentiment context and measures downstream financial utility under shared backtesting constraints.}
    \label{fig:architecture}
\end{figure*}

\subsection{Dataset}

\textbf{\begin{figure}[h]
    \centering
    \includegraphics[width=0.98\linewidth]{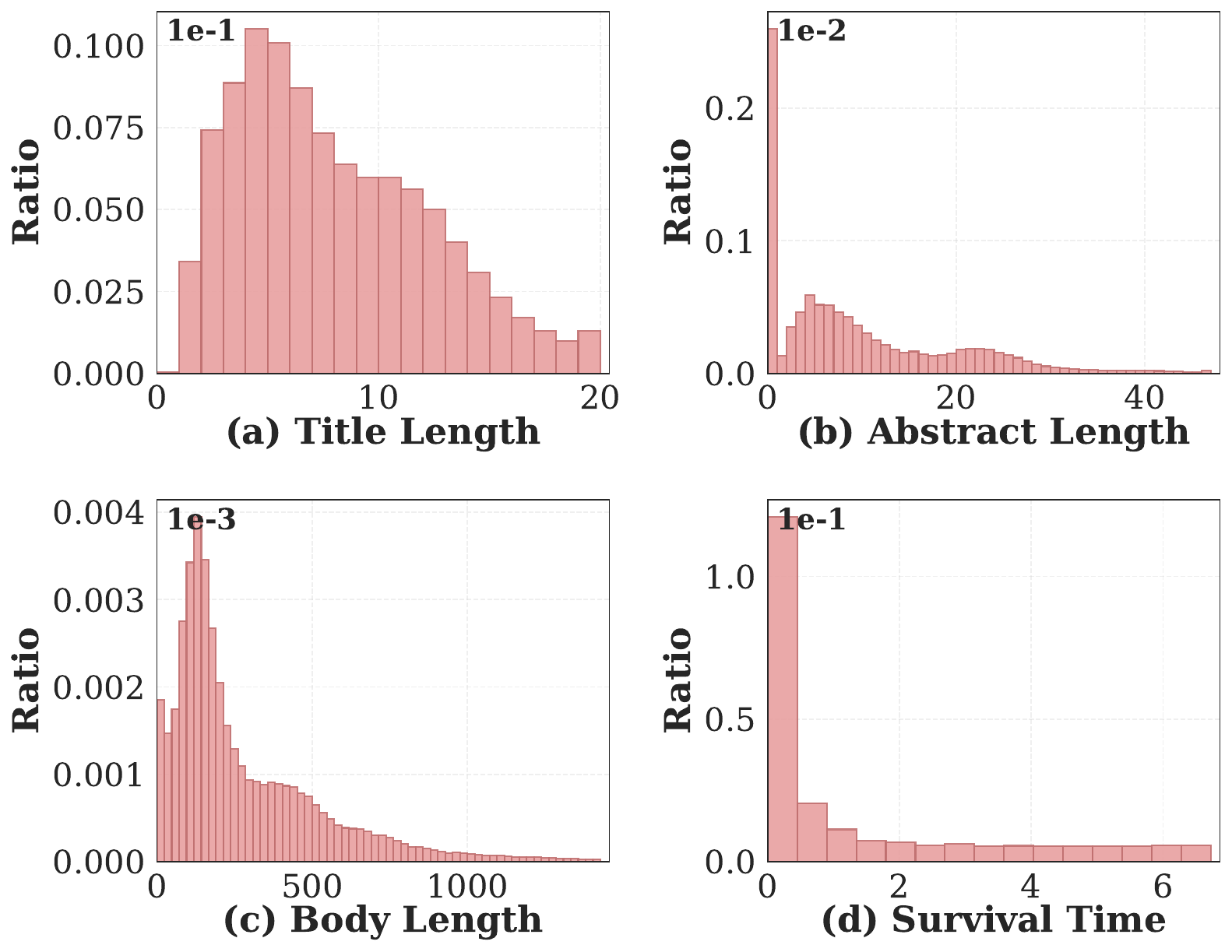}
    \caption{\textbf{Key statistics of the W3$^{\alpha}$ dataset.} (a-c) Distributions of text lengths indicate a preference for concise information; (d) Distribution of survival time highlights the rapid decay of information value in Web3.}
    \label{fig:user_timespan}
\end{figure}}

\subsubsection{Data Collection.}
For news collection, we have direct access to the backend repository of CoinMeta\footnote{Please refer to Appendix~\ref{sec:ethics} for Ethical Use of Data and Informed Consent statement.}. The data collection window spans from \textbf{January 1, 2022} to \textbf{January 1, 2026}, covering a diverse spectrum of information, including mainstream financial news, exchange announcements, and project updates. 
To ensure data fidelity, we enforced a rigorous filtering protocol based on internal system flags. We strictly retained only records verified as valid publications, thereby excluding promotional spam and low-quality content. Furthermore, we verified compliance with legal standards to eliminate inflammatory content and misinformation. 
For each valid entry, we extracted the unique article identifier, headline, and full body text. Crucially, we preserved creation timestamps at \textbf{millisecond resolution}, enabling accurate temporal alignment with market observations used in downstream evaluation.
Parallel to the content, we collected user interaction logs. Beyond basic clicks, we collected fine-grained behavioral data: \textbf{likes, collects, and comments}, to capture explicit user preferences. To strictly adhere to privacy standards, all user identifiers were anonymized using secure hashing techniques.

\subsubsection{Data Filtering.} 
Regarding news content, we focused on removing noise to enhance semantic clarity. We stripped HTML tags used for page rendering, removed external hyperlinks, and eliminated special characters that are irrelevant to the financial context.
Regarding user interactions, we filtered out inactive users with fewer than 5 interaction records. This ensures sufficient historical data for modeling user preferences, consistent with the preprocessing standards of established benchmarks such as MIND ~\cite{wu2020mind}.

\subsubsection{Dataset Construction.} 
We organized the filtered raw data into structured samples to facilitate model training and evaluation. For general news click history, we constructed impression logs formatted as a tuple $\langle u, i, t, x_{\text{label}} \rangle$, where $u$ and $i$ represent the anonymized user ID and article ID, and $t$ denotes the impression timestamp. To ensure strict reproducibility and prevent temporal data leakage, we embedded the dataset partitioning strategy directly into the $x_{\text{label}}$ field: samples are sorted chronologically, with the first 80\% marked as training set ($0$), the subsequent 10\% as validation set ($1$), and the final 10\% as test set ($2$). Fine-grained behaviors such as likes, favorites, comments, and dislikes are stored in dedicated interaction tables containing the anonymized user identifier, article identifier, and interaction timestamp. The complete behavior-table schema is provided in Appendix~\ref{appendix:dataset}.

\subsubsection{Dataset Statistics}

Table~\ref{tab:dataset_statistics} summarizes the fundamental statistics of the W3$^{\alpha}$ dataset. The corpus contains a total of \textbf{732,526} news articles and \textbf{9,732} active users. Figure~\ref{fig:user_timespan} visualizes the distribution of key content and temporal attributes. Based on these statistics, we highlight three distinct characteristics that differentiate Web3 information consumption from general domains:

\begin{table}[!htbp]
\centering
\caption{Detailed statistics of the dataset.}
\label{tab:dataset_statistics}
\begin{tabular}{lr lr}
\toprule
\# News              & 732,526   & \# Users             & 9,732      \\
\# Keywords          & 7,050     & \# Like behavior     & 61,102     \\
Avg. title len.      & 46.83     & \# Favorite behavior & 189,368    \\
Avg. body len.       & 416.32    & \# Dislike behavior  & 4,253      \\
Avg. abstract len.   & 126.43    & \# Comment behavior  & 22,386     \\
\bottomrule
\end{tabular}
\end{table}

\noindent\textbf{Conciseness and Velocity.}
As shown in Table~\ref{tab:dataset_statistics}, the average length of news bodies is \textbf{416.32} words. This short length reflects the Web3 ecosystem's priority on speed and readability. In a market driven by high-frequency events, information is often delivered in a concise format that can be consumed under tight decision timelines.

\noindent\textbf{Utility-Oriented Interaction.}
An observation is the higher number of "Favorite" behaviors (\textbf{189,368}) than "Like" behaviors (\textbf{61,102}). Because favorites explicitly preserve content for later access, this pattern is consistent with a more utility-oriented mode of information consumption and motivates evaluating recommendation beyond immediate engagement alone.

\noindent\textbf{Extreme Temporal Sensitivity.}
Figure~\ref{fig:user_timespan}(d) depicts the distribution of news survival time. The distribution is heavily skewed towards zero, indicating that the relevance of most Web3 news decays rapidly after publication. This statistical evidence underscores the high-frequency nature of the crypto market, where information value is transient. This motivates recommendation models that can accommodate rapid updates, since otherwise relevant information may quickly lose decision value as market conditions change. For complete data schema, preprocessing pipeline, and temporal statistics, see Appendix~\ref{appendix:dataset}.

\subsection{Trading Utility Evaluation Protocol}

To complement ranking evaluation with downstream decision utility, we use a standardized trading protocol that consumes the recommended news under a fixed execution environment. The protocol converts visible news into \textbf{sentiment factors}, summarizes them in a structured market memo, and provides this context to the trading agent together with technical market information. The resulting decisions are then evaluated under shared transaction costs and risk constraints.

The evaluation protocol contains four components: \textit{temporal alignment}, \textit{sentiment factor extraction}, \textit{market-memo conditioning}, and \textit{trade execution}. Keeping this interface fixed across paired settings allows downstream differences to reflect the information context available to the trader under the same execution rules.

\noindent\textbf{Temporal Alignment and Information Scope.} We strictly align the recommendation stream with trading time to prevent look-ahead bias. The simulation operates on a continuous time axis $t$. For a user $u$ on date $d$, the recommender generates a top-$K$ list of news items, denoted as $\mathcal{N}_{u,d}$.

However, traders do not access all daily news instantly. We introduce a visibility window $\Delta t_{\text{window}}$ (set to 24 hours). At any specific minute $t$, the effective information set $\mathcal{N}_{u,t}$ contains only the items published recently:
\begin{equation}
\mathcal{N}_{u,t} = \{ n \in \mathcal{N}_{u,d} \mid 0 \le t - t_n^{\text{pub}} \le \Delta t_{\text{window}} \}
\end{equation}
where $t_n^{\text{pub}}$ is the publication timestamp of news $n$. Expired news is removed from the agent's context.

\noindent\textbf{Sentiment factor extraction.} We translate the visible news set $\mathcal{N}_{u,t}$ into a compact, market-level sentiment representation. For each item $n_i\in\mathcal{N}_{u,t}$, FinBERT outputs a probability simplex
$\mathbf{p}_i \triangleq \big(p_i^{\mathrm{pos}},p_i^{\mathrm{neu}},p_i^{\mathrm{neg}}\big)^{\top}$.
We summarise $\mathbf{p}_i$ by a signed polarity score $s_i$ and an associated confidence score $c_i$:
\begin{equation}
\begin{aligned}
\mathbf{w} &\triangleq (1,0,-1)^{\top}, \\[2pt]
 s_i &\triangleq \mathbf{w}^{\top}\mathbf{p}_i = p_i^{\mathrm{pos}} - p_i^{\mathrm{neg}} \in [-1,1], \\[4pt]
 c_i &\triangleq \lVert\mathbf{p}_i\rVert_{\infty} = \max\bigl\{p_i^{\mathrm{pos}}, p_i^{\mathrm{neu}}, p_i^{\mathrm{neg}}\bigr\} \in [0,1].
\end{aligned}
\end{equation}

Let $N\triangleq|\mathcal{N}_{u,t}|$. We aggregate $\{(s_i,c_i)\}_{i=1}^{N}$ into a five-dimensional factor vector
$\mathbf{f}_{u,t}\triangleq(S,D,I,\mathrm{BBR},E)^{\top}$, capturing direction, divergence, intensity, bull--bear balance, and extremeness:
\begin{equation}
\begin{aligned}
\mathbf{f}_{u,t} &\triangleq (S,D,I,\mathrm{BBR},E)^{\top},\\
S &\triangleq \frac{1}{N}\sum_{i=1}^{N}s_i,\qquad
D \triangleq \sqrt{\frac{1}{N}\sum_{i=1}^{N}(s_i-S)^2},\qquad
I \triangleq S \cdot \log(1+N),\\
\mathrm{BBR} &\triangleq
\frac{\sum_{i=1}^{N}\mathbb{1}\{p_i^{\mathrm{pos}}=c_i\}+1}{\sum_{i=1}^{N}\mathbb{1}\{p_i^{\mathrm{neg}}=c_i\}+1},\qquad
E \triangleq \frac{1}{N}\sum_{i=1}^{N}\mathbb{1}\{c_i>\tau\},\ \tau=0.7,
\end{aligned}
\end{equation}

\noindent\textbf{Market Memo Interface.} To present the numerical factors to the trading agent in a consistent form, we map $(S, D, I, \text{BBR}, E)$ into a structured natural-language Market Analysis Memo using predefined thresholds. The memo standardizes how news-derived context enters the downstream decision process and follows three steps:
\begin{enumerate}[leftmargin=*]
    \item \textbf{Status Description:} We convert sentiment scores into descriptive labels (e.g., strongly bullish or high disagreement) based on predefined thresholds.
    \item \textbf{Regime Classification:} We classify the market state into specific regimes (e.g., Overheating Risk when $E$ is high).
    \item \textbf{Action Guidance:} For each regime, we append strategic guidelines covering entry conditions and risk management.
\end{enumerate}
The agent combines this qualitative memo with technical indicators (e.g., price trends) to output the final trading action.

\noindent\textbf{Execution and Backtesting.} The execution engine calculates the financial outcome of the agent's decisions. We explicitly model market frictions to ensure realism. Let $\Delta Q_t$ be the change in position size and $P_t$ be the asset price. The transaction cost $C_t$ includes both trading fees ($\gamma_{\text{fee}}$) and slippage ($\gamma_{\text{slip}}$):
\begin{equation}
C_t = (\gamma_{\text{fee}} + \gamma_{\text{slip}}) \cdot |\Delta Q_t| \cdot P_t
\end{equation}
The user's equity $E_{t+1}$ updates based on price movements and costs:
\begin{equation}
E_{t+1} = E_t + Q_t \cdot (P_{t+1} - P_t) - C_t
\end{equation}
This accounting applies the same transaction-cost model across settings, providing a consistent measure of downstream financial utility.

\begin{table*}[t!]
    \centering
    \caption{Performance comparison of various recommendation baselines on the W3$^{\alpha}$ benchmark. \textbf{Bold} and \underline{underlined} values denote the best and second-best performance.}
    \label{tab:recommender_results}
    \small
    \setlength{\tabcolsep}{3pt}%
    \begin{tabular}{l|cc|ccc|ccc|ccc}
        \toprule
        \multirow{2}{*}{\textbf{Methods}} & \multirow{2}{*}{\textbf{AUC}} & \multirow{2}{*}{\textbf{MRR}} & \multicolumn{3}{c|}{\textbf{NDCG@K}} & \multicolumn{3}{c|}{\textbf{Recall@K}} & \multicolumn{3}{c}{\textbf{Precision@K}} \\
        \cmidrule(lr){4-6} \cmidrule(lr){7-9} \cmidrule(lr){10-12}
        & & & @10 & @20 & @50 & @10 & @20 & @50 & @10 & @20 & @50 \\
        \midrule
        
        \multicolumn{12}{l}{\textit{\textbf{General Recommenders}}} \\
        \midrule
        ItemCF & 0.528{\scriptsize$\pm$0.003} & 0.315{\scriptsize$\pm$0.002} & 0.358{\scriptsize$\pm$0.003} & 0.382{\scriptsize$\pm$0.003} & 0.425{\scriptsize$\pm$0.004} & 0.285{\scriptsize$\pm$0.003} & 0.348{\scriptsize$\pm$0.004} & 0.425{\scriptsize$\pm$0.003} & 0.198{\scriptsize$\pm$0.002} & 0.174{\scriptsize$\pm$0.002} & 0.085{\scriptsize$\pm$0.001} \\
        UserCF & 0.515{\scriptsize$\pm$0.004} & 0.328{\scriptsize$\pm$0.003} & 0.342{\scriptsize$\pm$0.004} & 0.375{\scriptsize$\pm$0.003} & 0.418{\scriptsize$\pm$0.004} & 0.268{\scriptsize$\pm$0.003} & 0.335{\scriptsize$\pm$0.003} & 0.428{\scriptsize$\pm$0.004} & 0.185{\scriptsize$\pm$0.002} & 0.168{\scriptsize$\pm$0.002} & 0.083{\scriptsize$\pm$0.001} \\
        BPR & 0.545{\scriptsize$\pm$0.008} & 0.338{\scriptsize$\pm$0.006} & 0.382{\scriptsize$\pm$0.007} & 0.408{\scriptsize$\pm$0.007} & 0.448{\scriptsize$\pm$0.006} & 0.312{\scriptsize$\pm$0.007} & 0.378{\scriptsize$\pm$0.006} & 0.445{\scriptsize$\pm$0.008} & 0.218{\scriptsize$\pm$0.004} & 0.189{\scriptsize$\pm$0.004} & 0.089{\scriptsize$\pm$0.002} \\
        NCF & 0.558{\scriptsize$\pm$0.009} & 0.352{\scriptsize$\pm$0.007} & 0.395{\scriptsize$\pm$0.008} & 0.425{\scriptsize$\pm$0.007} & 0.465{\scriptsize$\pm$0.008} & 0.328{\scriptsize$\pm$0.008} & 0.395{\scriptsize$\pm$0.007} & 0.462{\scriptsize$\pm$0.009} & 0.232{\scriptsize$\pm$0.005} & 0.198{\scriptsize$\pm$0.004} & 0.092{\scriptsize$\pm$0.002} \\
        GRU4Rec & 0.552{\scriptsize$\pm$0.014} & 0.392{\scriptsize$\pm$0.011} & 0.418{\scriptsize$\pm$0.013} & 0.442{\scriptsize$\pm$0.012} & 0.478{\scriptsize$\pm$0.011} & 0.335{\scriptsize$\pm$0.010} & 0.408{\scriptsize$\pm$0.011} & 0.472{\scriptsize$\pm$0.012} & 0.238{\scriptsize$\pm$0.007} & 0.205{\scriptsize$\pm$0.006} & 0.095{\scriptsize$\pm$0.003} \\
        LightGCN & 0.565{\scriptsize$\pm$0.006} & 0.378{\scriptsize$\pm$0.005} & 0.415{\scriptsize$\pm$0.006} & 0.452{\scriptsize$\pm$0.005} & 0.488{\scriptsize$\pm$0.005} & 0.358{\scriptsize$\pm$0.005} & 0.428{\scriptsize$\pm$0.006} & 0.492{\scriptsize$\pm$0.006} & 0.252{\scriptsize$\pm$0.004} & 0.214{\scriptsize$\pm$0.003} & 0.098{\scriptsize$\pm$0.002} \\
        SASRec & 0.582{\scriptsize$\pm$0.005} & 0.398{\scriptsize$\pm$0.004} & 0.445{\scriptsize$\pm$0.005} & 0.475{\scriptsize$\pm$0.005} & 0.508{\scriptsize$\pm$0.004} & 0.378{\scriptsize$\pm$0.004} & 0.448{\scriptsize$\pm$0.005} & 0.512{\scriptsize$\pm$0.005} & 0.265{\scriptsize$\pm$0.003} & 0.224{\scriptsize$\pm$0.003} & 0.102{\scriptsize$\pm$0.002} \\
        \midrule
        
        \multicolumn{12}{l}{\textit{\textbf{News-specific Recommenders}}} \\
        \midrule
        DKN & 0.595{\scriptsize$\pm$0.007} & 0.418{\scriptsize$\pm$0.005} & 0.465{\scriptsize$\pm$0.006} & 0.498{\scriptsize$\pm$0.006} & 0.535{\scriptsize$\pm$0.005} & 0.395{\scriptsize$\pm$0.006} & 0.472{\scriptsize$\pm$0.006} & 0.548{\scriptsize$\pm$0.007} & 0.278{\scriptsize$\pm$0.004} & 0.236{\scriptsize$\pm$0.003} & 0.108{\scriptsize$\pm$0.002} \\
        NPA & 0.608{\scriptsize$\pm$0.006} & 0.428{\scriptsize$\pm$0.005} & 0.482{\scriptsize$\pm$0.006} & 0.512{\scriptsize$\pm$0.005} & 0.548{\scriptsize$\pm$0.005} & 0.412{\scriptsize$\pm$0.005} & 0.485{\scriptsize$\pm$0.006} & 0.542{\scriptsize$\pm$0.006} & 0.290{\scriptsize$\pm$0.004} & 0.243{\scriptsize$\pm$0.003} & 0.111{\scriptsize$\pm$0.002} \\
        LSTUR & 0.615{\scriptsize$\pm$0.013} & 0.468{\scriptsize$\pm$0.010} & 0.505{\scriptsize$\pm$0.012} & 0.532{\scriptsize$\pm$0.011} & 0.565{\scriptsize$\pm$0.010} & 0.428{\scriptsize$\pm$0.009} & 0.502{\scriptsize$\pm$0.010} & 0.568{\scriptsize$\pm$0.011} & 0.302{\scriptsize$\pm$0.006} & 0.251{\scriptsize$\pm$0.005} & 0.114{\scriptsize$\pm$0.003} \\
        NAML & 0.628{\scriptsize$\pm$0.005} & 0.455{\scriptsize$\pm$0.004} & 0.502{\scriptsize$\pm$0.005} & 0.545{\scriptsize$\pm$0.004} & 0.582{\scriptsize$\pm$0.004} & 0.445{\scriptsize$\pm$0.004} & 0.518{\scriptsize$\pm$0.005} & 0.588{\scriptsize$\pm$0.005} & 0.312{\scriptsize$\pm$0.003} & 0.259{\scriptsize$\pm$0.003} & 0.118{\scriptsize$\pm$0.002} \\
        NRMS & 0.642{\scriptsize$\pm$0.004} & 0.478{\scriptsize$\pm$0.003} & 0.532{\scriptsize$\pm$0.004} & 0.565{\scriptsize$\pm$0.004} & 0.598{\scriptsize$\pm$0.003} & 0.462{\scriptsize$\pm$0.004} & 0.538{\scriptsize$\pm$0.004} & 0.605{\scriptsize$\pm$0.004} & 0.325{\scriptsize$\pm$0.003} & 0.269{\scriptsize$\pm$0.002} & 0.121{\scriptsize$\pm$0.001} \\
        PLM-NR & 0.655{\scriptsize$\pm$0.008} & 0.492{\scriptsize$\pm$0.007} & 0.548{\scriptsize$\pm$0.008} & 0.582{\scriptsize$\pm$0.007} & 0.615{\scriptsize$\pm$0.007} & 0.478{\scriptsize$\pm$0.006} & 0.555{\scriptsize$\pm$0.007} & 0.622{\scriptsize$\pm$0.008} & 0.336{\scriptsize$\pm$0.004} & 0.278{\scriptsize$\pm$0.004} & 0.124{\scriptsize$\pm$0.002} \\
        \midrule
        
\multicolumn{12}{l}{\textit{\textbf{LLM-based Recommenders}}} \\
        \midrule
        Prompt4NR & \underline{0.672}{\scriptsize$\pm$0.011} & \underline{0.518}{\scriptsize$\pm$0.009} & \underline{0.575}{\scriptsize$\pm$0.010} & \underline{0.608}{\scriptsize$\pm$0.009} & \underline{0.642}{\scriptsize$\pm$0.009} & \underline{0.505}{\scriptsize$\pm$0.008} & \underline{0.582}{\scriptsize$\pm$0.009} & \textbf{0.652}{\scriptsize$\pm$0.009} & \underline{0.355}{\scriptsize$\pm$0.006} & \underline{0.291}{\scriptsize$\pm$0.005} & \underline{0.130}{\scriptsize$\pm$0.003} \\
        GPT4Rec & \textbf{0.685}{\scriptsize$\pm$0.004} & \textbf{0.535}{\scriptsize$\pm$0.003} & \textbf{0.592}{\scriptsize$\pm$0.004} & \textbf{0.625}{\scriptsize$\pm$0.003} & \textbf{0.658}{\scriptsize$\pm$0.003} & \textbf{0.522}{\scriptsize$\pm$0.003} & \textbf{0.598}{\scriptsize$\pm$0.004} & \underline{0.648}{\scriptsize$\pm$0.004} & \textbf{0.368}{\scriptsize$\pm$0.002} & \textbf{0.299}{\scriptsize$\pm$0.002} & \textbf{0.133}{\scriptsize$\pm$0.001} \\
        \bottomrule
    \end{tabular}
\end{table*}

\section{Experiments}

In this section, we evaluate the \textbf{W3$^{\alpha}$} benchmark from two
complementary perspectives:
\textbf{(i) recommendation quality}, measured by standard ranking metrics, and
\textbf{(ii) downstream financial utility}, measured through agent-based trading
backtests under unified execution frictions. RQ1 establishes the recommendation-side
benchmark, RQ2 evaluates the complementary downstream utility protocol, and RQ3--RQ4
use diagnostic and stress-test analyses to characterize when that downstream utility
becomes less stable. Detailed sentiment reports and reasoning traces are provided in
Appendix~\ref{app:sentiment}.

We aim to answer the following research questions:
\begin{itemize}[leftmargin=*,nosep]
    \item \textbf{RQ1 (Recommendation):}
    How do state-of-the-art recommendation paradigms perform in Web3 news recommendation?

    \item \textbf{RQ2 (Downstream Utility):}
    Under the fixed trading protocol, how does adding news-derived sentiment context change realized return and risk relative to technical-only input?

    \item \textbf{RQ3 (Diagnostic):}
    How is sentiment dispersion in recommended news associated with the stability of downstream trading outcomes?

    \item \textbf{RQ4 (Stress Test):}
    In a high-dispersion aggressive setting, how does broadening the tradable asset universe affect downstream robustness?
\end{itemize}

\subsection{Recommendation Experiment Setting}

\subsubsection{Baselines}

To evaluate W3$^{\alpha}$, we implement methods from three representative
recommendation paradigms. Detailed descriptions are provided in
Appendix~\ref{app:base}.

\begin{itemize}[leftmargin=*,nosep]
    \item \textbf{General Recommenders:}
    ItemCF~\cite{sarwar2001item}, UserCF~\cite{miller1995grouplens},
    BPR~\cite{rendle2012bpr}, NCF~\cite{he2017neural},
    GRU4Rec~\cite{hidasi2015session}, SASRec~\cite{kang2018self},
    and LightGCN~\cite{he2020lightgcn}.
    These methods mainly rely on collaborative signals.

    \item \textbf{News-specific Recommenders:}
    DKN~\cite{wang2018dkn}, NPA~\cite{wu2019npa},
    LSTUR~\cite{an2019neural}, NAML~\cite{wu2019neural},
    NRMS~\cite{wu2019nrms}, and PLM-NR~\cite{wu2021empowering}.
    These methods additionally model textual news content.

    \item \textbf{LLM-based Recommenders:}
    Prompt4NR~\cite{zhang2023prompt} and GPT4Rec~\cite{li2023gpt4rec},
    which use large language models for semantic reasoning and recommendation.
\end{itemize}

\subsubsection{Metrics}

We evaluate recommendation quality using AUC, MRR, NDCG@$K$, Recall@$K$,
and Precision@$K$. Formal definitions are provided in
Appendix~\ref{app:maetric}. We report NDCG, Recall, and Precision at
$K\in\{10,20,50\}$.

\subsection{Downstream Trading Evaluation Setting}

Under unified trading constraints, we directly obtain real user interaction
data from the platform's backend database and internal evaluation system.
We first filter candidate users by their interaction volume and construct
virtual traders. We instantiate five distinct trader personas to capture
different Web3 risk profiles:
\{\textit{Conservative}, \textit{Balanced}, \textit{Swing},
\textit{Aggressive}, \textit{Altcoin}\}.

Our primary evaluation uses a 7-day backtest window
(Jan.\ 18--25, 2025), processing over 76,000 multi-timeframe OHLCV bars
across approximately 3,400 observation epochs.
To evaluate robustness, we additionally vary the backtest horizon to 3 and
14 days around the same market episode and repeat the paired evaluation over
three additional 7-day periods representing distinct market regimes.
Unless otherwise stated, the persona definitions, execution constraints,
and evaluation metrics remain unchanged.

To evaluate downstream utility, we employ a paired design comparing the
\textbf{News-Augmented Strategy (NAS)} with the \textbf{Technical-Only Strategy (TOS)}.
Both use the same personas, market inputs, execution rules, and risk constraints;
the distinction is that NAS additionally receives the structured news-derived market
memo defined in Section~3.3, whereas TOS receives technical context only. We evaluate
the resulting trading outcomes using \textbf{Cumulative Return (CR)},
\textbf{Standard Deviation (S.D.)}, the \textbf{Sharpe Ratio (SR)}, and
\textbf{Maximum Drawdown (MDD)}.
Detailed formulations are provided in Appendix~\ref{app:trading}.

\noindent\textbf{Backtest sufficiency and robustness.}
The primary 7-day setting contains a dense sequence of decision points and
covers heterogeneous short-term market dynamics, including liquidity
injections, panic selling, and sideways oscillation.
Beyond this reference setting, Tables~\ref{tab:sentiment_main} and
\ref{tab:cross_regime} explicitly examine sensitivity to both the evaluation
horizon and market regime.
Detailed sampling configurations and market visualizations are provided in
Appendix~\ref{app:backtest}.

\subsection{Performance Analysis on Ranking (RQ1)}

\noindent\textbf{Performance of LLM-based Methods.}
As shown in Table~\ref{tab:recommender_results}, LLM-based recommenders
achieve the strongest overall ranking performance.
GPT4Rec performs best on most metrics, followed closely by Prompt4NR,
and both outperform the strongest conventional news-specific baselines.
This advantage suggests that richer semantic modeling is particularly useful
for Web3 news, where articles often contain domain-specific terminology and
implicit market signals.

\noindent\textbf{Importance of Content Understanding.}
News-specific recommenders such as NRMS and PLM-NR consistently outperform
general recommenders such as SASRec and LightGCN.
General recommenders rely heavily on user--item interaction patterns, whereas
Web3 news has a short lifespan and therefore provides limited interaction
history for newly published items.
Content-aware models can instead represent incoming articles from their text,
making semantic information especially important in this setting.

\noindent\textbf{Performance with Pre-trained Encoders.}
Within the news-specific category, models using pre-trained language models,
such as PLM-NR, generally outperform methods based on simpler word
representations, such as DKN.
This further indicates that richer semantic representations are beneficial
for modeling financial news and user interests.

\begin{figure*}[t!]
    \centering
    \includegraphics[width=0.96\textwidth]{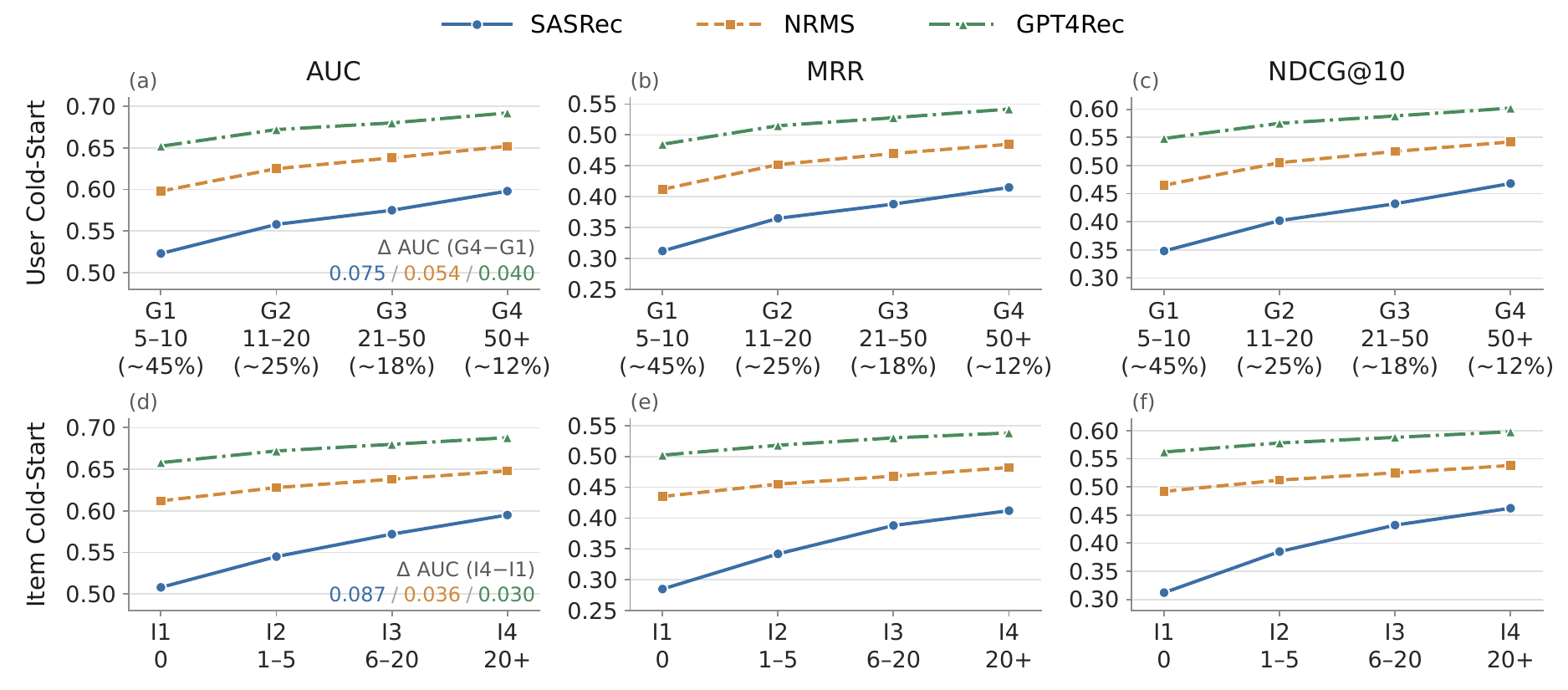}
    \vspace{-2mm}
    \caption{
    \textbf{Cold-start robustness on W3$^{\alpha}$.}
    Performance of SASRec, NRMS, and GPT4Rec under increasing user-history
    (top) and item-history (bottom) availability.
    }
    \label{fig:cold_start}
    \vspace{-2mm}
\end{figure*}

\noindent\textbf{User cold-start robustness.}
We further examine how recommendation quality changes as user history becomes
sparser. Users are divided by the number of training interactions into
G1 (5--10, $\sim$45\%), G2 (11--20, $\sim$25\%),
G3 (21--50, $\sim$18\%), and G4 (50+, $\sim$12\%).
As shown in the top row of Figure~\ref{fig:cold_start}, all three models
benefit from additional history, but their sensitivity to sparsity differs.
From G4 to G1, the AUC decrease is 0.075 for SASRec, compared with
0.054 for NRMS and 0.040 for GPT4Rec.
MRR and NDCG@10 exhibit the same overall pattern, showing that content-aware
and pre-trained semantic models depend less on long user histories.

\noindent\textbf{Item cold-start robustness.}
We next group test items by their available training interactions:
I1 (0), I2 (1--5), I3 (6--20), and I4 (20+).
The bottom row of Figure~\ref{fig:cold_start} shows a stronger contrast for
newly published articles.
On strictly unseen items (I1), SASRec reaches an AUC of 0.508, whereas
NRMS and GPT4Rec retain AUCs of 0.612 and 0.658, respectively.
The I4--I1 AUC gap is 0.087 for SASRec, but only 0.036 for NRMS and
0.030 for GPT4Rec.
These results reinforce the importance of content-based semantic
representations in Web3 news recommendation, where newly published items
often have little or no interaction history.

\begin{table*}[t!]
\centering
\caption{
\textbf{Effect of sentiment-factor augmentation across backtest horizons.}
NAS is compared with TOS over 3-, 7-, and 14-day windows.
}
\label{tab:sentiment_main}

\renewcommand{\arraystretch}{0.90}
\setlength{\tabcolsep}{4pt}

\resizebox{\textwidth}{!}{%
\begin{tabular}{c l l r r c c c c}
\toprule
\textbf{Window} &
\textbf{Persona} &
\textbf{Strategy} &
\textbf{Trials} &
\textbf{Obs.\ Epochs} &
\textbf{$\Delta$ Return (pp)} &
\textbf{$\Delta$ Sharpe} &
\textbf{$\Delta$ MDD (pp)} &
\textbf{Win Rate} \\
\midrule

\multirow{6}{*}{\textbf{3d}}
& P1 & Conservative (4h, 3$\times$)
& 6 & 96
& $+7.28$ & $+0.28$ & $-19.27$ & 66.7\% \\

& P2 & Balanced (15min, 5$\times$)
& 6 & 384
& $+30.90$ & $+1.14$ & $-20.36$ & \textbf{100\%} \\

& P3 & Swing (1h, 5$\times$)
& 6 & 324
& $+2.03$ & $+0.01$ & $-9.00$ & 33.3\% \\

& P4 & Aggressive (15min, 8$\times$)
& 6 & 384
& $-23.06$ & $-0.75$ & $+9.42$ & 0\% \\

& P5 & Altcoin (1h, 5$\times$)
& 6 & 288
& $+10.95$ & $+1.19$ & $-1.72$ & \textbf{100\%} \\

& \multicolumn{2}{l}{\textbf{All (P1--P5)}}
& \textbf{30} & $\sim$\textbf{1,500}
& \textbf{$+5.62$}
& \textbf{$+0.37$}
& \textbf{$-8.18$}
& \textbf{60.0\%} \\

\midrule

\multirow{6}{*}{\textbf{7d}}
& P1 & Conservative (4h, 3$\times$)
& 6 & 224
& $+11.82$ & $+0.40$ & $-21.94$ & 66.7\% \\

& P2 & Balanced (15min, 5$\times$)
& 6 & 896
& $\mathbf{+34.52}$ & $\mathbf{+1.28}$ & $-11.11$ & \textbf{100\%} \\

& P3 & Swing (1h, 5$\times$)
& 6 & 756
& $+7.49$ & $+0.36$ & $-9.17$ & 66.7\% \\

& P4 & Aggressive (15min, 8$\times$)
& 6 & 896
& $-2.59$ & $+0.18$ & $+2.81$ & 33.3\% \\

& P5 & Altcoin (1h, 5$\times$)
& 6 & 672
& $\mathbf{+15.86}$ & $\mathbf{+2.12}$ & $-9.34$ & \textbf{100\%} \\

& \multicolumn{2}{l}{\textbf{All (P1--P5)}}
& \textbf{30} & $\sim$\textbf{3,400}
& $\mathbf{+13.42 \pm 5.50}$
& $\mathbf{+0.87}$
& $\mathbf{-9.75}$
& \textbf{80.0\%} \\

\midrule

\multirow{6}{*}{\textbf{14d}}
& P1 & Conservative (4h, 3$\times$)
& 6 & 448
& $+1.56$ & $+0.09$ & $-2.81$ & 66.7\% \\

& P2 & Balanced (15min, 5$\times$)
& 6 & 1,792
& $+10.29$ & $+0.51$ & $-5.44$ & \textbf{100\%} \\

& P3 & Swing (1h, 5$\times$)
& 6 & 1,512
& $+2.58$ & $-0.19$ & $-2.63$ & 66.7\% \\

& P4 & Aggressive (15min, 8$\times$)
& $4^{\dagger}$ & 1,792
& $+7.63$ & $+0.31$ & $+1.36$ & \textbf{100\%} \\

& P5 & Altcoin (1h, 5$\times$)
& 6 & 1,344
& $+8.45$ & $+0.99$ & $-0.32$ & \textbf{100\%} \\

& \multicolumn{2}{l}{\textbf{All (P1--P5)}}
& \textbf{28} & $\sim$\textbf{6,900}
& \textbf{$+5.99$}
& \textbf{$+0.34$}
& \textbf{$-2.21$}
& \textbf{85.7\%} \\

\bottomrule
\end{tabular}
}

\raggedright
\scriptsize
\textit{Note:}
The 3-day results are evaluated on the overlapping prefix of the 7-day backtests.
The 14-day setting uses four independent trials with cross-label pairing.
$^{\dagger}$One P4 user remained inactive across all four 14-day trials.
Overall paired tests for the 7-day experiment:
Wilcoxon signed-rank $p=0.010$;
Cohen's $d=0.63$;
paired $t$-test $p=0.029$.

\end{table*}

\subsection{Downstream Utility under News Augmentation (RQ2)}

Table~\ref{tab:sentiment_main} reports the paired NAS--TOS comparison in the
primary 7-day setting. NAS shows an aggregate excess return of
$+13.42\pm5.50$ pp with an 80.0\% win rate, together with a positive
$\Delta$Sharpe ($+0.87$) and lower aggregate drawdown
($\Delta$MDD $=-9.75$ pp). The paired return difference is supported by
Wilcoxon ($p=0.010$) and paired $t$-tests ($p=0.029$), with Cohen's
$d=0.63$.

\noindent\textbf{Robustness across backtest horizons.}
The aggregate NAS advantage remains positive when the evaluation horizon is
shortened to 3 days or extended to 14 days.
Across the 3-, 7-, and 14-day windows, $\Delta$Return is
$+5.62$, $+13.42$, and $+5.99$ pp, respectively.
The corresponding $\Delta$Sharpe values remain positive
($+0.37$, $+0.87$, and $+0.34$), while aggregate drawdown is reduced
($\Delta$MDD $=-8.18$, $-9.75$, and $-2.21$ pp).
These results indicate that the observed NAS--TOS difference is not confined
to the original 7-day horizon, although its magnitude varies with the
evaluation length.

We further observe three strategy-level patterns:
\begin{itemize}[leftmargin=*,nosep]
    \item \textbf{Return--risk improvements co-move in the primary setting.}
    In the 7-day experiment, four of five personas exhibit both a positive
    $\Delta$Sharpe and reduced drawdown, suggesting that the aggregate return
    improvement is not simply driven by greater risk exposure.

    \item \textbf{Balanced and Altcoin strategies are comparatively stable.}
    P2 and P5 maintain 100\% NAS win rates across all three tested horizons,
    although the magnitude of their return gains varies with window length.

    \item \textbf{High-leverage strategies are more horizon-sensitive.}
    P4 changes from a strongly negative excess return over 3 days
    ($-23.06$ pp) to a positive excess return over 14 days
    ($+7.63$ pp), indicating greater sensitivity to the amount of temporal
    context available for decision making.
\end{itemize}

\noindent\textbf{Robustness across market regimes.}
We further repeat the paired NAS--TOS evaluation over three additional
7-day periods covering a policy-driven bull breakout, an abrupt bearish
shock, and a sustained capitulation crash.
As shown in Table~\ref{tab:cross_regime}, aggregate $\Delta$Return remains
positive across all three regimes ($+0.32$, $+4.82$, and $+6.61$ pp).
Aggregate $\Delta$Sharpe is also positive, while $\Delta$MDD remains
negative in each regime.
The magnitude and persona-level effects nevertheless vary across market
conditions, indicating that sentiment augmentation provides
regime-dependent rather than uniform benefits.

\begin{table*}[t!]
\centering
\caption{
\textbf{Cross-regime robustness of sentiment-factor augmentation.}
NAS is compared with TOS across three additional 7-day market regimes.
$\Delta$ denotes NAS$-$TOS; negative $\Delta$MDD indicates lower downside risk.
}
\label{tab:cross_regime}

\vspace{-0.08in}

\small
\renewcommand{\arraystretch}{0.88}
\setlength{\tabcolsep}{4pt}
\setlength{\aboverulesep}{1.5pt}
\setlength{\belowrulesep}{1.5pt}

\resizebox{0.85\textwidth}{!}{%
\begin{tabular}{l l r r c c c c}
\toprule
\textbf{Persona} &
\textbf{Strategy} &
\textbf{Trials} &
\textbf{Obs.\ Epochs} &
\textbf{$\Delta$ Return (pp)} &
\textbf{$\Delta$ Sharpe} &
\textbf{$\Delta$ MDD (pp)} &
\textbf{Win Rate} \\
\midrule

\multicolumn{8}{l}{\textit{\textbf{W2: Policy Bull Breakout}}} \\
\midrule
P1 & Conservative (4h, 3$\times$)  & 6 & 224 & $+1.46$ & $+1.22$ & $-1.17$ & 66.7\% \\
P2 & Balanced (15min, 5$\times$)   & 6 & 896 & $-6.22$ & $-0.37$ & $-2.87$ & 33.3\% \\
P3 & Swing (1h, 5$\times$)         & 6 & 756 & $+0.42$ & $+0.14$ & $-0.50$ & 66.7\% \\
P4 & Aggressive (15min, 8$\times$) & 6 & 896 & $+2.80$ & $+0.23$ & $-0.90$ & 66.7\% \\
P5 & Altcoin (1h, 5$\times$)       & 6 & 672 & $+3.15$ & $+1.10$ & $-3.39$ & \textbf{100\%} \\
\multicolumn{2}{l}{\textbf{All (P1--P5)}} &
\textbf{30} &
$\sim$\textbf{3,400} &
$\mathbf{+0.32 \pm 1.61}$ &
$\mathbf{+0.46}$ &
$\mathbf{-1.76}$ &
\textbf{66.7\%} \\

\midrule
\multicolumn{8}{l}{\textit{\textbf{W3: Tariff Shock Bear}}} \\
\midrule
P1 & Conservative (4h, 3$\times$)  & 6 & 224 & $+9.79$ & $+1.42$ & $-10.23$ & 66.7\% \\
P2 & Balanced (15min, 5$\times$)   & 6 & 896 & $+0.96$ & $+0.08$ & $-3.95$  & 33.3\% \\
P3 & Swing (1h, 5$\times$)         & 6 & 756 & $+7.12$ & $+0.80$ & $-2.41$  & 66.7\% \\
P4 & Aggressive (15min, 8$\times$) & 6 & 896 & $+7.47$ & $-0.15$ & $-14.89$ & 66.7\% \\
P5 & Altcoin (1h, 5$\times$)       & 6 & 672 & $-1.24$ & $-0.20$ & $+1.29$  & 33.3\% \\
\multicolumn{2}{l}{\textbf{All (P1--P5)}} &
\textbf{30} &
$\sim$\textbf{3,400} &
$\mathbf{+4.82 \pm 2.72}$ &
$\mathbf{+0.39}$ &
$\mathbf{-6.04}$ &
\textbf{53.3\%} \\

\midrule
\multicolumn{8}{l}{\textit{\textbf{W4: Capitulation Crash}}} \\
\midrule
P1 & Conservative (4h, 3$\times$)  & 6 & 224 & $-3.47$ & $-0.77$ & $+3.65$ & $0\%^{\dagger}$ \\
P2 & Balanced (15min, 5$\times$)   & 6 & 896 & $+20.33$ & $+0.84$ & $-7.78$ & \textbf{100\%} \\
P3 & Swing (1h, 5$\times$)         & 6 & 756 & $+3.53$ & $+0.07$ & $-6.09$ & 33.3\% \\
P4 & Aggressive (15min, 8$\times$) & 6 & 896 & $+9.74$ & $+0.75$ & $-5.44$ & \textbf{100\%} \\
P5 & Altcoin (1h, 5$\times$)       & 6 & 672 & $+2.90$ & $+0.34$ & $-2.02$ & 66.7\% \\
\multicolumn{2}{l}{\textbf{All (P1--P5)}} &
\textbf{30} &
$\sim$\textbf{3,400} &
$\mathbf{+6.61 \pm 3.95}$ &
$\mathbf{+0.24}$ &
$\mathbf{-3.54}$ &
\textbf{60.0\%} \\

\bottomrule
\end{tabular}%
}
\end{table*}

Together, the horizon and regime analyses show positive aggregate NAS--TOS
differences beyond the primary 7-day setting, while also showing that their
magnitude depends on both the temporal horizon and market condition.

\subsection{Sentiment Dispersion and Outcome Stability (RQ3)}

\noindent\textbf{Experimental setup.}
Table~\ref{tab:dispersion} examines how internal disagreement within the
recommended news list is associated with the stability of downstream trading
outcomes under sentiment augmentation.
For each user $u$ at time $t$, we compute a FinBERT-based sentiment score
$s_i$ for every visible news item $i\in\mathcal{N}_{u,t}$, and define the
average sentiment $S_{u,t}$ and sentiment dispersion $D_{u,t}$ as the standard
deviation of the item-level sentiment scores.
We then aggregate $D_{u,t}$ into a user-level dispersion score and examine its
association with excess return $\Delta R$ through three complementary views:
(i) within-persona matching between low- and high-dispersion agents,
(ii) global threshold grouping, and
(iii) extreme-case comparison using risk metrics.

\noindent\textbf{Insights.}
Across the three analyses, higher dispersion is more consistently associated
with greater outcome variability than with a stable directional shift in mean return:
\begin{itemize}[leftmargin=*,nosep]
    \item \textbf{Within-persona reliability gap.}
    Holding the same strategy template fixed, low-dispersion agents outperform
    high-dispersion agents in 4/5 personas, with an average gap of
    $\Delta_{\text{low}-\text{high}}=+7.85$ pp.
    The Conservative exception also shows that dispersion is not a
    deterministic predictor of mean return.

    \item \textbf{Variance amplification at scale.}
    In the global split, the standard deviation of $\Delta R$ rises from
    $7.74$ to $25.52$ in the high-dispersion group, while its range widens
    from $[-4.4,+19.5]$ to $[-23.2,+75.9]$.
    The variance difference is significant under Levene's test
    ($p=0.047$), whereas the mean does not exhibit a stable shift.

    \item \textbf{Higher downside risk under extreme dispersion.}
    In the bottom-3 versus top-3 comparison, the high-dispersion subset has
    higher return volatility ($12.61$ vs.\ $9.74$) and larger drawdown
    ($27.08\%$ vs.\ $19.16\%$), reinforcing the interpretation of dispersion
    as a variance amplifier.
\end{itemize}

\noindent\textbf{Takeaway.}
Within this evaluation protocol, sentiment dispersion is therefore useful as a
diagnostic confidence indicator: lower dispersion is associated with more stable
outcomes, whereas higher dispersion is associated with greater variability and
downside exposure without a consistent directional shift in mean return.

\begin{table}[!htbp]
\centering
\caption{
\textbf{Analysis of Sentiment Dispersion.}
$\Delta R$ denotes excess return.
High dispersion is associated with greater outcome variance and downside risk.
}
\label{tab:dispersion}

\renewcommand{\arraystretch}{1.3}

\resizebox{\columnwidth}{!}{%
\begin{tabular}{l c c c c}
\toprule

\rowcolor{gray!15}
\multicolumn{5}{c}{\textbf{Panel A. Within-Persona Analysis (Strategy Controlled)}} \\
\textbf{Strategy} &
\textbf{$\Delta R_{\text{Low}}$} &
\textbf{$\Delta R_{\text{High}}$} &
\textbf{Diff.} &
\textbf{Low Wins?} \\
\midrule
Conservative & $-4.43\%$  & $+8.53\%$  & $-12.96$ & \ding{55} \\
Balanced     & $+21.10\%$ & $+6.55\%$  & $+14.55$ & \ding{51} \\
Swing        & $+14.18\%$ & $+8.95\%$  & $+5.23$  & \ding{51} \\
Aggressive   & $+6.62\%$  & $-23.16\%$ & $+29.78$ & \ding{51} \\
Altcoin      & $+19.49\%$ & $+16.82\%$ & $+2.67$  & \ding{51} \\
\midrule
\textbf{Mean} &
$\mathbf{+11.39\%}$ &
$+3.54\%$ &
$\mathbf{+7.85}$ &
\textbf{80\%} \\

\midrule
\rowcolor{gray!15}
\multicolumn{5}{c}{\textbf{Panel B. Global Grouping Analysis (Low vs.\ High Disp.)}} \\
\textbf{Group} &
\textbf{Win Rate} &
\textbf{Mean $\Delta R$} &
\textbf{S.D. $\Delta R$} &
\textbf{Range $\Delta R$} \\
\midrule
Low ($<0.45$) &
\textbf{83.3\%} &
$+9.76\%$ &
$\mathbf{7.74\%}$ &
$[-4.4,+19.5]$ \\
High ($\geq0.45$) &
77.8\% &
$+15.86\%$ &
$25.52\%$ &
$[-23.2,+75.9]$ \\

\midrule
\rowcolor{gray!15}
\multicolumn{5}{c}{\textbf{Panel C. Extreme Case Validation (Risk Metrics)}} \\
\textbf{Group} &
\textbf{Return} &
\textbf{S.D.} &
\textbf{MDD} &
\textbf{Sharpe} \\
\midrule
Bottom-3 (Low) &
$-11.72\%$ &
$\mathbf{9.74\%}$ &
$\mathbf{19.16\%}$ &
$-0.90$ \\
Top-3 (High) &
$-5.24\%$ &
$12.61\%$ &
$27.08\%$ &
$-0.03$ \\
\bottomrule
\end{tabular}%
}

\raggedright
\small
\textit{Note:}
Low/high dispersion follows the grouping definition of each panel.
All percentage values are reported in \%.

\vspace{-2mm}
\end{table}

\subsection{Portfolio Breadth as a High-Dispersion Stress Test (RQ4)}

\noindent\textbf{Experimental setup.}
We next use portfolio breadth as a controlled stress test for a failure case in
which sentiment context is difficult to execute under an aggressive, high-leverage
strategy.
We use the worst-performing aggressive persona (P4) as a stress-test case and
construct a controlled variant (P4B) with the same user, leverage
($8\times$), decision frequency, and trading logic, but a larger tradable asset
universe.
We rerun paired backtests and report excess return $\Delta R$, win rate, and
downside risk in Table~\ref{tab:multicurrency}.

\noindent\textbf{Results and insights.}
In this stress-test setting, broadening the asset universe changes the observed
return--risk profile of the high-dispersion aggressive strategy:
\begin{itemize}[leftmargin=*,nosep]
    \item \textbf{From unstable to consistently non-worse.}
    Under the constrained asset universe, sentiment augmentation yields a
    50\% win rate and negative excess return ($\Delta R=-8.27\%$).
    With the broader universe, the win rate reaches 100\% and
    $\Delta R$ becomes positive ($+5.87\%$).

    \item \textbf{Risk improves together with performance.}
    The absolute NAS return improves from $-25.87\%$ to $-2.92\%$, while
    MDD decreases from $33.93\%$ to $27.37\%$.
    This suggests that a broader candidate universe can reduce concentration
    when sentiment signals are difficult to execute on a small set of assets.
\end{itemize}

\noindent\textbf{Takeaway.}
Within this controlled stress test, a broader tradable universe is associated
with lower concentration and a more favorable return--risk profile, illustrating
one practical way to reduce the observed high-dispersion failure mode.

\begin{table}[!htbp]
\centering
\caption{
\textbf{Asset-universe stress test (P4 vs.\ P4B).}
P4 and P4B share the same strategy and leverage and differ in the size of the
tradable asset universe.
}
\label{tab:multicurrency}

\setlength{\tabcolsep}{4pt}

\resizebox{0.85\columnwidth}{!}{%
\begin{tabular}{l c c c}
\toprule
\textbf{Metric} &
\textbf{P4 (2 Assets)} &
\textbf{P4B (6 Assets)} &
\textbf{$\Delta$} \\
\midrule

Win Rate &
50\% &
\textbf{100\%} &
\textbf{+50 pp} \\

Mean $\Delta R$ &
$-8.27\%$ &
$\mathbf{+5.87\%}$ &
$\mathbf{+14.14}$ pp \\

Mean Return (NAS) &
$-25.87\%$ &
$\mathbf{-2.92\%}$ &
$+22.95$ pp \\

Mean MDD (NAS) &
$33.93\%$ &
$\mathbf{27.37\%}$ &
$-6.56$ pp \\

\bottomrule
\end{tabular}%
}

\vspace{-2mm}
\end{table}

\section{Conclusion}
We presented W3$^{\alpha}$, a News-to-Alpha benchmark built from an enterprise Web3 information platform that combines standard recommendation evaluation with a complementary downstream trading protocol under realistic execution frictions. Ranking metrics remain the primary measure of recommendation quality, while the trading protocol exposes an additional decision-centric dimension of utility. Across the evaluated horizons and market regimes, NAS shows positive aggregate return and risk-adjusted differences over TOS, although the magnitude varies with market conditions. Diagnostic analyses further show that higher sentiment dispersion is associated with less stable downstream outcomes, and a controlled asset-universe stress test illustrates one setting in which broader portfolio choice reduces concentration-related failures. Overall, W3$^{\alpha}$ provides a practical testbed for studying recommendation quality together with downstream decision utility in high-stakes information markets.

\newpage
\bibliographystyle{ACM-Reference-Format}
\bibliography{references}

\newpage
\onecolumn
\appendix

\section{Detailed Recommendation Experiment Setting}
\label{appendix:Recommendation}

In this section, we provide detailed descriptions of all baseline methods evaluated on our benchmark and the formal definitions of all evaluation metrics used in our experiments.

\subsection{Baseline Methods}
\label{app:base}

To comprehensively assess the effectiveness of our benchmark, we evaluate a diverse set of baselines spanning three categories: general-purpose recommenders, news-specific recommenders, and LLM-based recommenders.

\subsubsection{General-Purpose Recommenders}

To establish foundational performance references on our benchmark, we include the following widely adopted recommendation methods:

\begin{itemize}[leftmargin=*]
    \item ItemCF: A classic collaborative filtering method that recommends items based on item-item similarity.
    \item UserCF: A user-based collaborative filtering approach that recommends items preferred by similar users.
    \item BPR: Bayesian Personalized Ranking that optimizes pairwise ranking loss for implicit feedback.
    \item NCF: Neural Collaborative Filtering that employs neural networks to model user-item interactions.
    \item GRU4Rec: A session-based model that uses GRU to capture sequential behavior patterns.
    \item SASRec: Self-Attentive Sequential Recommendation with unidirectional self-attention.
    \item LightGCN: A simplified graph convolution network for collaborative filtering.
\end{itemize}

\subsubsection{News-Specific Recommenders}

To evaluate domain-specific modeling capabilities on our benchmark, we include the following news-specific recommenders:

\begin{itemize}[leftmargin=*]
    \item DKN: Deep Knowledge-aware Network that incorporates knowledge graph embeddings into news representations.
    \item NPA: Neural News Recommendation with Personalized Attention for word and news selection.
    \item LSTUR: Models both long-term and short-term user interests using GRU networks.
    \item NAML: Attentive Multi-view Learning that exploits multiple news attributes, including title, body, and category.
    \item NRMS: Applies multi-head self-attention for both news encoding and user modeling.
    \item PLM-NR: Leverages pre-trained language models such as BERT for news text encoding.
\end{itemize}

\subsubsection{LLM-Based Recommenders}

To assess the potential of large language models in news recommendation within our benchmark, we include the following LLM-based recommenders:

\begin{itemize}[leftmargin=*]
    \item Prompt4NR: Adapts pre-trained language models for news recommendation through prompt learning.
    \item GPT4Rec: Leverages generative LLMs for recommendation via in-context learning and natural language generation.
\end{itemize}

\subsection{Evaluation Metrics}
\label{app:maetric}

Let $\mathcal{U}$ denote the set of users, and for each user $u \in \mathcal{U}$, let $\mathcal{T}_u$ denote the set of test impressions. For each impression, the recommender system generates a ranked list of $K$ candidate news articles.

\subsubsection{Area Under the ROC Curve (AUC)}
AUC measures the probability that a randomly chosen positive sample is ranked higher than a randomly chosen negative sample. For a user $u$ with positive set $\mathcal{P}_u$ and negative set $\mathcal{N}_u$, the AUC is defined as:
\begin{equation}
\text{AUC} = \frac{1}{|\mathcal{U}|} \sum_{u \in \mathcal{U}} \frac{\sum_{i \in \mathcal{P}_u} \sum_{j \in \mathcal{N}_u} \mathbb{1}[\hat{y}_{u,i} > \hat{y}_{u,j}]}{|\mathcal{P}_u| \cdot |\mathcal{N}_u|}
\end{equation}
where $\hat{y}_{u,i}$ denotes the predicted score for user $u$ on item $i$, and $\mathbb{1}[\cdot]$ is the indicator function.

\subsubsection{Mean Reciprocal Rank (MRR)}
MRR evaluates the ranking quality by computing the reciprocal of the rank position of the first relevant item. It is defined as:
\begin{equation}
\text{MRR} = \frac{1}{|\mathcal{Q}|} \sum_{q=1}^{|\mathcal{Q}|} \frac{1}{\text{rank}_q}
\end{equation}
where $\mathcal{Q}$ denotes the set of all test queries, and $\text{rank}_q$ is the position of the first relevant item in the ranked list for query $q$. If no relevant item is retrieved, the reciprocal rank is set to 0.

\subsubsection{Normalized Discounted Cumulative Gain (NDCG@K)}
NDCG@K measures the ranking quality of the top-$K$ recommendations by assigning higher importance to relevant items appearing at earlier positions. The Discounted Cumulative Gain (DCG) at position $K$ is:
\begin{equation}
\text{DCG@}K = \sum_{i=1}^{K} \frac{2^{rel_i} - 1}{\log_2(i + 1)}
\end{equation}
where $rel_i \in \{0, 1\}$ is the relevance label of the item at position $i$. The Ideal DCG (IDCG) is computed by sorting all items by their true relevance in descending order:
\begin{equation}
\text{IDCG@}K = \sum_{i=1}^{K} \frac{2^{rel_i^*} - 1}{\log_2(i + 1)}
\end{equation}
where $rel_i^*$ denotes the relevance of the $i$-th item in the ideal ranking. NDCG@K is then defined as:
\begin{equation}
\text{NDCG@}K = \frac{1}{|\mathcal{U}|} \sum_{u \in \mathcal{U}} \frac{\text{DCG@}K_u}{\text{IDCG@}K_u}
\end{equation}

\subsubsection{Recall@K}
Recall@K measures the proportion of relevant items that are successfully retrieved within the top-$K$ recommendations:
\begin{equation}
\text{Recall@}K = \frac{1}{|\mathcal{U}|} \sum_{u \in \mathcal{U}} \frac{|\mathcal{R}_u^K \cap \mathcal{G}_u|}{|\mathcal{G}_u|}
\end{equation}
where $\mathcal{R}_u^K$ denotes the set of top-$K$ recommended items for user $u$, and $\mathcal{G}_u$ denotes the ground-truth set of relevant items for user $u$.

\subsubsection{Precision@K}
Precision@K measures the proportion of recommended items in the top-$K$ list that are actually relevant:
\begin{equation}
\text{Precision@}K = \frac{1}{|\mathcal{U}|} \sum_{u \in \mathcal{U}} \frac{|\mathcal{R}_u^K \cap \mathcal{G}_u|}{K}
\end{equation}

In our experiments, we report NDCG, Recall, and Precision at $K \in \{10, 20, 50\}$ to provide a comprehensive view of recommendation performance across different list lengths.

\section{Detailed Trading Metrics}
\label{app:trading}

To comprehensively evaluate the financial utility of the recommendation algorithms, we employ three standard quantitative metrics alongside our proposed dispersion metric. Let $V_t$ denote the portfolio value at time $t$ (where $t=0, \dots, T$), and $r_t$ denote the periodic return at time $t$.

\subsection{Financial Performance Metrics}

\noindent\textbf{1. Cumulative Return (CR).} 
CR measures the aggregate percentage gain or loss of the portfolio over the entire backtesting period. It is defined as:
\begin{equation}
    \text{CR} = \frac{V_T - V_0}{V_0} \times 100\%
\end{equation}

\noindent\textbf{2. Sharpe Ratio (SR).} 
SR evaluates the risk-adjusted return, quantifying the excess return per unit of deviation risk. Assuming a risk-free rate $R_f$ (set to 0 for cryptocurrency contexts), the annualized Sharpe Ratio is calculated as:
\begin{equation}
    \text{SR} = \sqrt{252 \times K} \cdot \frac{\mathbb{E}[r_t] - R_f}{\sigma(r_t)}
\end{equation}
where $K$ represents the number of trading periods per day, $\mathbb{E}[r_t]$ is the expected value of periodic returns, and $\sigma(r_t)$ is the standard deviation of returns.

\noindent\textbf{3. Maximum Drawdown (MDD).} 
MDD measures the largest peak-to-trough decline in portfolio value, serving as a key indicator of downside risk. It is defined as:
\begin{equation}
    \text{MDD} = \max_{t \in [0, T]} \left( \frac{P_t - V_t}{P_t} \right) \times 100\%
\end{equation}
where $P_t = \max_{\tau \in [0, t]} V_\tau$ represents the rolling maximum portfolio value up to time $t$.

\subsection{Sentiment Dispersion Factor}
\label{}

To quantify the internal consistency of the sentiment signals within a recommendation list $\mathcal{N}_{u,t}$ (the set of news items recommended to user $u$ at time $t$), we introduce the \textbf{Dispersion Factor ($D$)}. 

First, we utilize FinBERT to compute a sentiment score $s_i \in [-1, 1]$ for each news item $i$, derived from the probability of positive ($p^{\text{pos}}$) and negative ($p^{\text{neg}}$) classes:
\begin{equation}
    s_i = p_i^{\text{pos}} - p_i^{\text{neg}}
\end{equation}

The Dispersion Factor $D_{u,t}$ is then defined as the standard deviation of these sentiment scores:
\begin{equation}
    D_{u,t} \triangleq \sqrt{\frac{1}{|\mathcal{N}_{u,t}|} \sum_{i \in \mathcal{N}_{u,t}} \left( s_i - \bar{s}_{u,t} \right)^2 }
\end{equation}
where $\bar{s}_{u,t} = \mathbb{E}_{i \in \mathcal{N}_{u,t}}[s_i]$ is the mean sentiment score. A higher $D_{u,t}$ indicates conflicting market signals (high variance), while a lower $D_{u,t}$ suggests a unified directional consensus.

\section{Dataset Details}
\label{appendix:dataset}

\subsection{Data Schema}

The W3$^{\alpha}$ dataset consists of one article table and five behavior tables. We provide the detailed schema for each table below.

\subsubsection{Article Table}

\begin{figure}[htbp]
    \centering
    \begin{adjustbox}{cfbox=gray!20 0.5pt, margin=1pt}
        \includegraphics[width=0.95\textwidth]{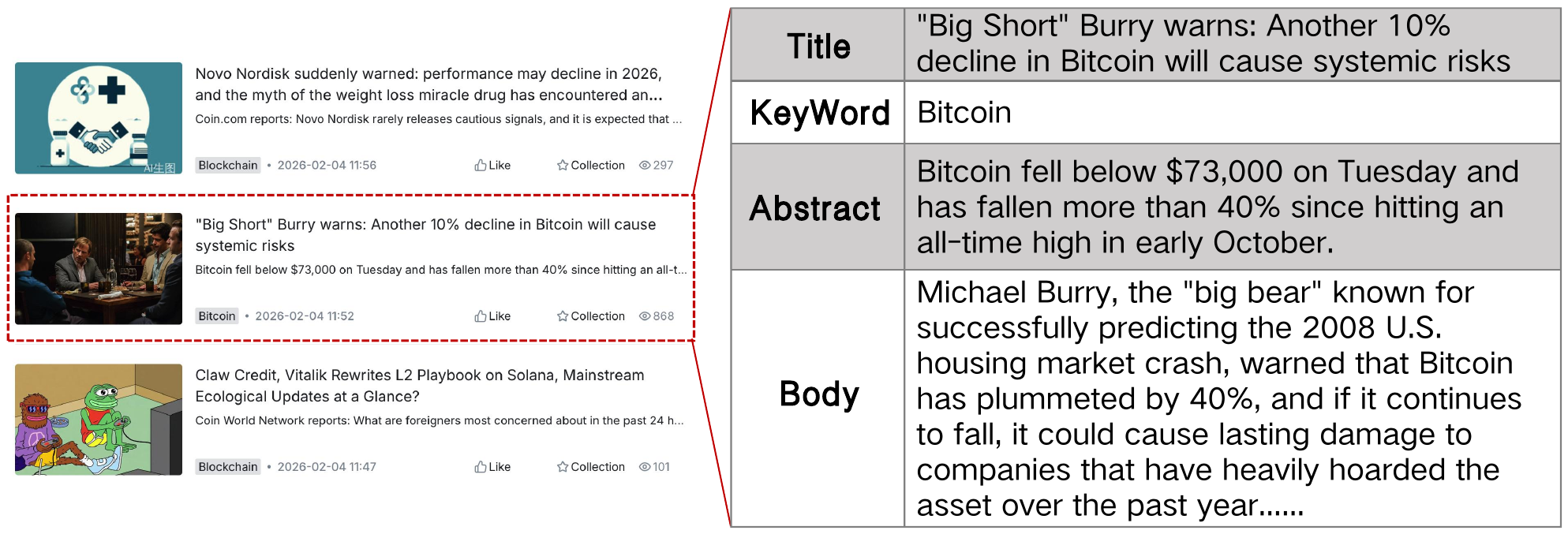} 
    \end{adjustbox}
    \caption{Illustration of the real-world user interface from the source Web3 information platform.}
    \label{fig:appendix_ui}
\end{figure}

Table~\ref{tab:article_schema} presents the schema of the article table (\texttt{cms\_article}), which contains 732,526 news articles with 14 attributes.To provide a concrete perspective on the data origin, Figure~\ref{fig:appendix_ui} illustrates the user interface of the source platform, showcasing how the metadata and content defined in the schema (e.g., \textit{title}, \textit{keywords}, and \textit{synopsis}) are presented to investors in the industrial-grade environment.

\begin{table}[!htbp]
\centering
\caption{Schema of the Article Table (\texttt{cms\_article}).}
\label{tab:article_schema}
\begin{tabular}{l|l|p{5.5cm}}
\toprule
\textbf{Field} & \textbf{Type} & \textbf{Description} \\
\midrule
\texttt{id} & Integer & Unique article identifier \\
\texttt{category\_id} & Integer & Category identifier for topic classification \\
\texttt{title} & String & Article headline \\
\texttt{ai\_synopsis} & String & AI-generated summary \\
\texttt{synopsis} & String & Human-written abstract \\
\texttt{currency\_id} & Integer & Associated cryptocurrency identifier \\
\texttt{keywords} & String & Comma-separated keyword tags \\
\texttt{is\_show} & Boolean & Visibility flag (1: visible, 0: hidden) \\
\texttt{content} & Text & Full article body in HTML format \\
\texttt{create\_time} & Timestamp & Publication time (milliseconds) \\
\texttt{update\_time} & Timestamp & Last modification time (milliseconds) \\
\texttt{language} & String & Language code (e.g., "en", "zh") \\
\texttt{data\_status} & Integer & Data validation status \\
\texttt{visit\_rank} & Float & Popularity score based on visit count \\
\bottomrule
\end{tabular}
\end{table}

\subsubsection{Behavior Tables}

The dataset includes five behavior tables capturing different types of user interactions. All behavior tables share an identical schema, as shown in Table~\ref{tab:behavior_schema}.

\begin{table}[!htbp]
\centering
\caption{Schema of Behavior Tables.}
\label{tab:behavior_schema}
\begin{tabular}{l|l|p{5.5cm}}
\toprule
\textbf{Field} & \textbf{Type} & \textbf{Description} \\
\midrule
\texttt{create\_by} & Integer & Anonymized user identifier \\
\texttt{article\_id} & Integer & Foreign key to \texttt{cms\_article.id} \\
\texttt{create\_time} & Datetime & Timestamp of the interaction \\
\bottomrule
\end{tabular}
\end{table}

Table~\ref{tab:behavior_files} summarizes the five behavior tables and their corresponding interaction types.

\begin{table}[!htbp]
\centering
\caption{Summary of Behavior Tables.}
\label{tab:behavior_files}
\begin{tabular}{l|l|r}
\toprule
\textbf{Table Name} & \textbf{Interaction Type} & \textbf{\# Records} \\
\midrule
\texttt{cms\_article\_click} & Click & -- \\
\texttt{cms\_article\_like} & Like & 61,102 \\
\texttt{cms\_article\_collect} & Favorite/Bookmark & 189,368 \\
\texttt{cms\_article\_comment} & Comment & 22,386 \\
\texttt{cms\_article\_dislike} & Dislike & 4,253 \\
\bottomrule
\end{tabular}
\end{table}

\subsection{Data Preprocessing}

We apply a comprehensive preprocessing pipeline to ensure data quality and consistency. The pipeline consists of the following stages:

\subsubsection{Text Cleaning}

\begin{itemize}[leftmargin=*]
    \item \textbf{HTML Tag Removal:} We strip all HTML tags from the \texttt{content} field using regular expression patterns, retaining only plain text for semantic analysis.
    \item \textbf{URL Filtering:} External hyperlinks and embedded media references are removed to eliminate noise unrelated to the financial content.
    \item \textbf{Special Character Normalization:} Non-standard Unicode characters, excessive whitespace, and formatting artifacts are normalized to ensure consistent text representation.
    \item \textbf{Empty Content Filtering:} Articles with empty or near-empty body text (fewer than 10 characters after cleaning) are excluded from the dataset.
\end{itemize}

\subsubsection{User Filtering}

\begin{itemize}[leftmargin=*]
    \item \textbf{Cold-Start User Removal:} Users with fewer than 5 total interactions across all behavior types are excluded. This threshold is consistent with established benchmarks such as MIND~\cite{wu2020mind} and ensures sufficient historical data for user preference modeling.
    \item \textbf{Bot Detection:} Users exhibiting abnormal interaction patterns (e.g., more than 500 interactions within a single hour) are flagged and removed to mitigate the impact of automated accounts.
\end{itemize}

\subsubsection{Temporal Processing}

\begin{itemize}[leftmargin=*]
    \item \textbf{Timestamp Unification:} Article timestamps (stored in milliseconds) and behavior timestamps (stored as datetime strings) are unified into a consistent datetime format with millisecond-level precision.
    \item \textbf{Timezone Normalization:} All timestamps are converted to UTC to ensure temporal consistency across the dataset.
    \item \textbf{Future Interaction Filtering:} Interactions with timestamps preceding the corresponding article's publication time are identified as data anomalies and removed.
\end{itemize}

\subsubsection{Data Splitting}

To ensure strict reproducibility and prevent temporal data leakage, we employ a chronological splitting strategy:

\begin{itemize}[leftmargin=*]
    \item \textbf{Training Set (80\%):} Interactions from the earliest 80\% of the timeline.
    \item \textbf{Validation Set (10\%):} Interactions from the subsequent 10\% of the timeline.
    \item \textbf{Test Set (10\%):} Interactions from the final 10\% of the timeline.
\end{itemize}

This temporal split ensures that models are evaluated on future data, reflecting real-world deployment scenarios where recommendations must generalize to unseen time periods.

\subsection{Temporal Distribution}

\begin{figure}[h]
\centering
\includegraphics[width=0.9\linewidth]{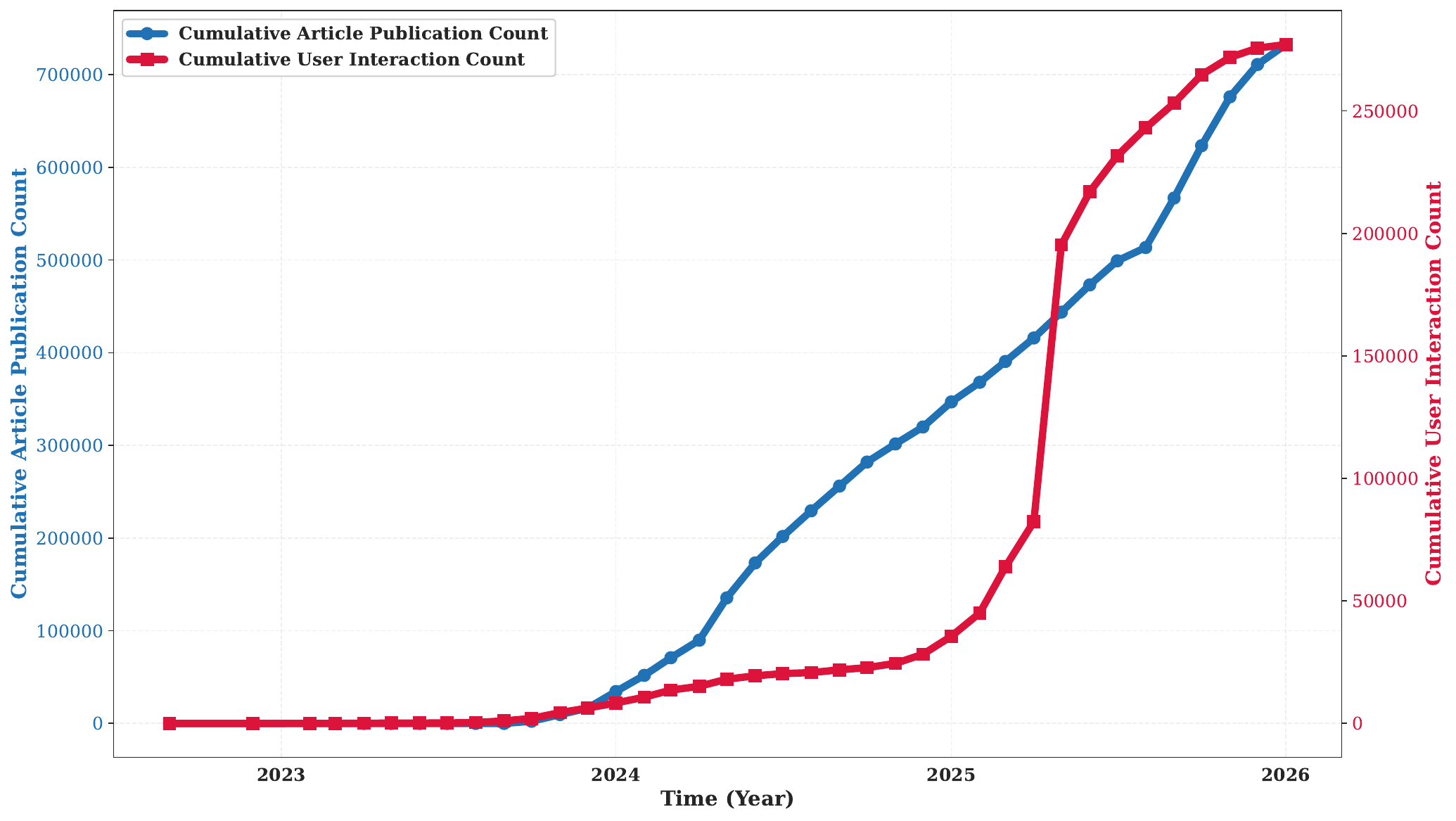}
\caption{Cumulative distribution of article publications and user interactions over time. The blue line represents the cumulative article count, while the red line represents the cumulative interaction count.}
\label{fig:cumulative_distribution}
\end{figure}

Figure~\ref{fig:cumulative_distribution} illustrates the cumulative growth of article publications and user interactions over the data collection period. The dataset spans from January 2022 to January 2026, capturing the full lifecycle of the Web3 market, including both bull and bear market phases.

\begin{figure}[h]
\centering
\includegraphics[width=0.7\linewidth]{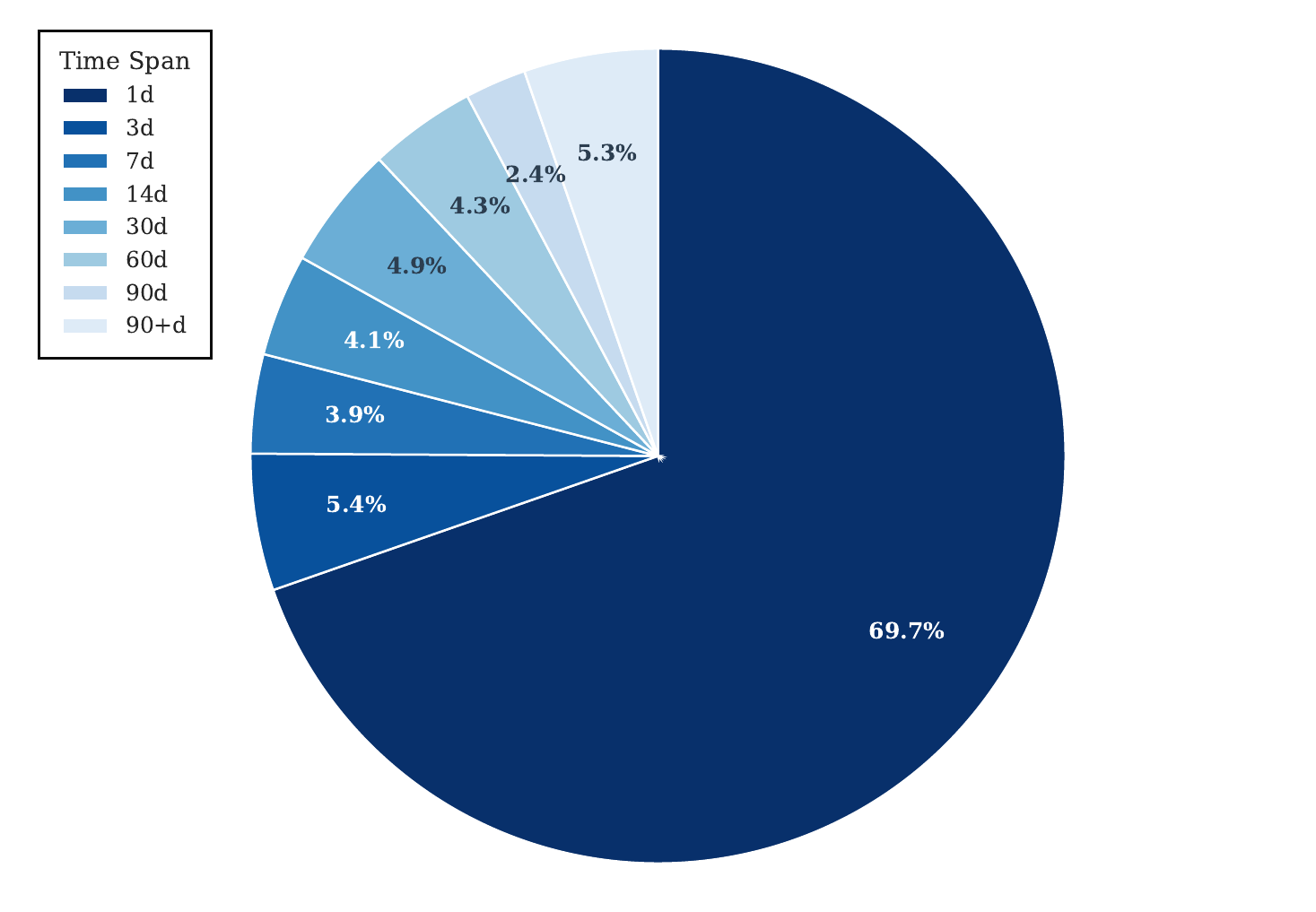}

\caption{Distribution of user activity time spans. The majority of users (69.7\%) are active for only a single day, highlighting the transient nature of Web3 information consumption.}
\label{fig:user_timespan_pie}
\end{figure}

Figure~\ref{fig:user_timespan_pie} presents the distribution of user activity time spans, defined as the duration between a user's first and last interaction. Notably, 69.7\% of users have an activity span of only 1 day, indicating a high proportion of transient users. This characteristic poses unique challenges for user modeling, as the majority of users provide limited behavioral signals.

\subsection{Content Characteristics Analysis}

\begin{figure}[htbp]
    \centering
    \includegraphics[width=0.85\textwidth]{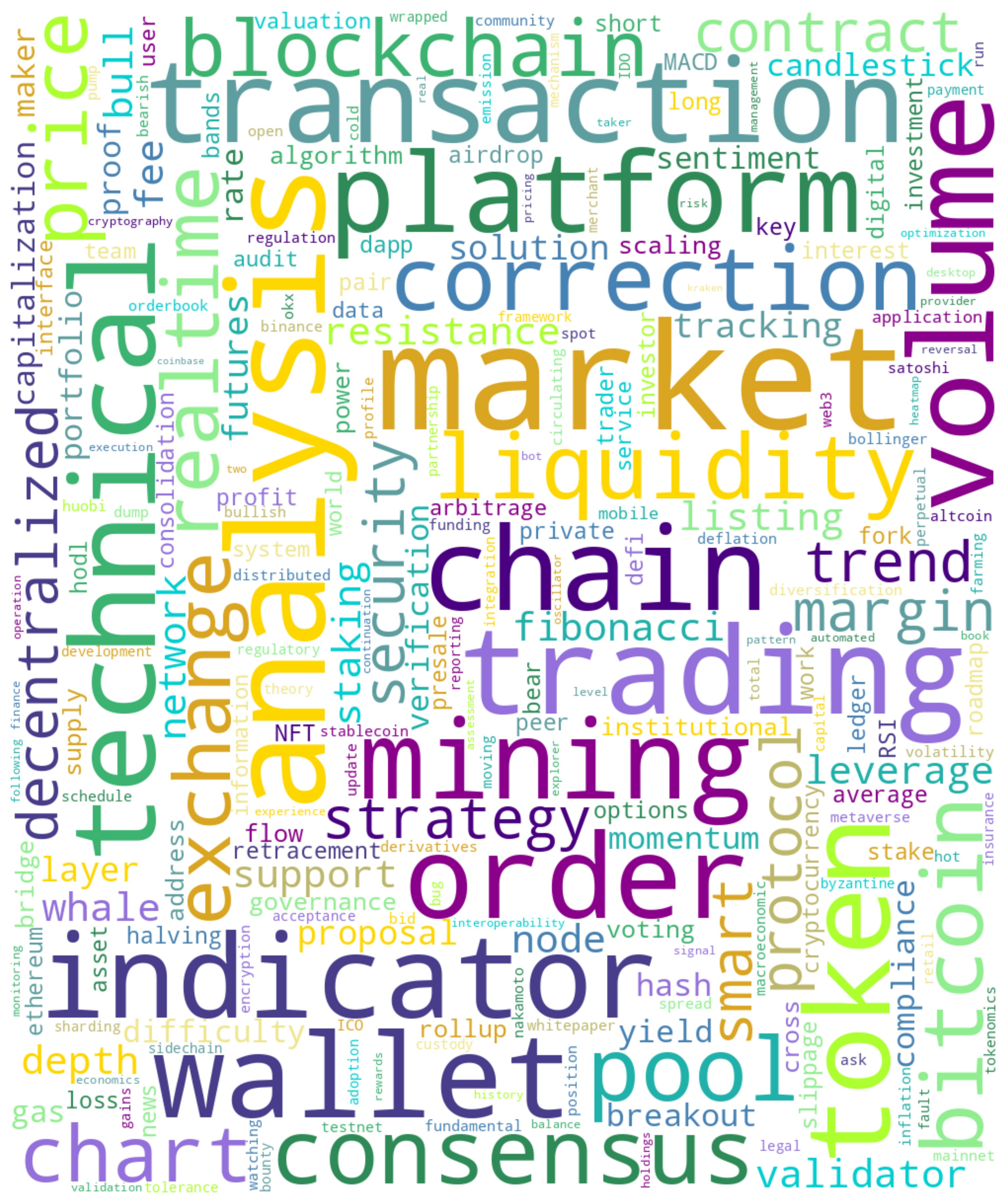}
    \caption{Word cloud visualization of content themes in the W3$^{\alpha}$ corpus. }
    \label{fig:wordcloud}
\end{figure}

To characterize the thematic distribution of Web3 news, we analyze the keyword landscape across the 732,526 articles in our corpus. Figure~\ref{fig:wordcloud} presents a word cloud visualization of translated English terms, with frequency-weighted sizing revealing the dominant content themes.

\section{Detail Backtesting Setting}
\label{app:backtest}

We adopt a one-week evaluation horizon for two reasons. First, cryptocurrency markets are structurally characterized by high volatility, continuous (24/7) trading, and short-lived microstructure dynamics, which jointly produce a high density of decision points and tradable opportunities. Consequently, a seven-day window is typically sufficient to elicit statistically meaningful differences in agent behavior and risk management, while limiting the confounding effects of longer-horizon regime drift.

\begin{figure}[!htbp]
  \centering
  \includegraphics[width=\linewidth]{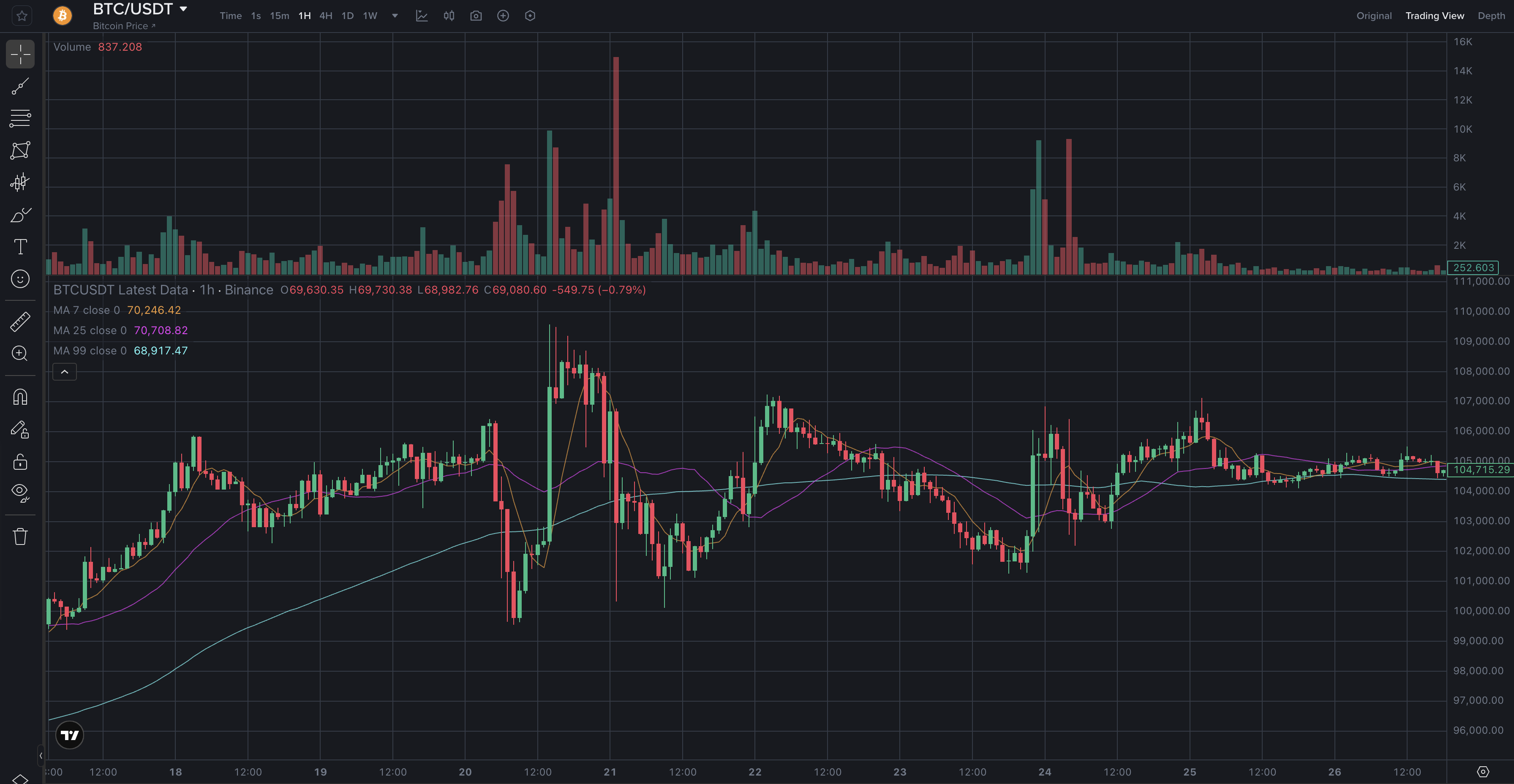}
  \caption{BTC price dynamics and trading volume over the primary backtest period.
}
  \label{fig:trading}
\end{figure}

Second, as shown in Fig.~\ref{fig:trading}, we focus on 2025-01-18 to 2025-01-25 because this interval contains pronounced shifts in Bitcoin realized volatility, market participation, and trading volume. This combination yields a highly liquid yet stress-testing environment that is particularly informative for evaluating robustness under extreme conditions (e.g., rapid sentiment reversals, liquidation cascades, and transient order-flow imbalances). Importantly, despite the elevated turbulence, the aggregate price evolution over the selected week remains predominantly range-bound with large oscillations, rather than being dominated by a single persistent directional trend. This mitigates the risk that observed performance differences are mechanically driven by trend-following exposure, and instead emphasizes the agent’s ability to operate under volatility clustering and mixed-regime signals.

Table~\ref{tab:backtest_protocol} summarizes the shared execution environment (time span, initial capital, costs, and risk constraints) and the information set available at each decision point. Unless explicitly stated, these settings are held constant across runs so that performance differences can be attributed to the agent prompts and persona designs rather than to changes in market frictions or data access. In particular, we model realistic perpetual-futures frictions (taker fees, slippage, and funding) and update equity using the accounting identity in the table caption, where transaction costs are proportional to traded notional.

\begin{table*}[h]
\centering
\caption{Backtesting protocol and execution environment. All parameters are held constant across every backtest run unless noted otherwise. Transaction costs follow the Binance USDT-M perpetual futures fee schedule (VIP-0 taker tier). Equity updates follow $E_{t+1} = E_t + Q_t (P_{t+1} - P_t) - C_t$, where $C_t = (\gamma_{\text{fee}} + \gamma_{\text{slip}}) \cdot |\Delta Q_t| \cdot P_t$.}
\label{tab:backtest_protocol}
\resizebox{\textwidth}{!}{%
\begin{tabular}{l l l l}
\toprule
\textbf{Category} & \textbf{Parameter} & \textbf{Value} & \textbf{Description} \\
\midrule
\multirow{3}{*}{\textbf{Temporal Scope}}
  & Backtest window           & Jan.\ 18--25, 2025 (7 days)           & Fixed across all runs \\
  & Market regime             & Post-correction recovery + sell-off   & BTC $-7.4\%$ to $+3.2\%$ intra-window \\
  & News sentiment window     & Jan.\ 18--24 (7 daily reports)        & 50 personalized articles per user per day \\
\midrule
\multirow{3}{*}{\textbf{Capital}}
  & Initial equity            & 1{,}000 USDT                          & Identical across all runs \\
  & Settlement                & USDT (Tether)                         & Binance perpetual futures denomination \\
  & Leverage range            & 3$\times$--8$\times$ (persona-dependent) & See Table~\ref{tab:persona_config} \\
\midrule
\multirow{5}{*}{\textbf{Execution Frictions}}
  & Trading fee $\gamma_{\text{fee}}$    & 5 bps (0.05\%) per side    & Binance VIP-0 taker fee \\
  & Slippage $\gamma_{\text{slip}}$      & 2 bps (0.02\%) per side    & Conservative estimate for top-6 pairs \\
  & Total round-trip cost                & 14 bps (0.14\%)            & $2 \times (\gamma_{\text{fee}} + \gamma_{\text{slip}})$ \\
  & Cost application          & Every open and close event             & Applied to $|\Delta Q_t| \cdot P_t$ \\
  & Funding rate              & Actual 8h funding from Binance         & Charged to positions held across settlement \\
\midrule
\multirow{5}{*}{\textbf{Risk Controls}}
  & Max simultaneous positions & 3                                     & Code-enforced backend constraint \\
  & Max margin utilization     & $\leq 90\%$                           & Code-enforced; agent self-warns at $>70\%$ \\
  & Min position size          & $\geq 12$ USDT                       & Code-enforced; filters dust orders \\
  & BTC/ETH position cap       & Equity $\times$ leverage cap          & E.g., $1{,}000 \times 5 = 5{,}000$ USDT \\
  & Altcoin position cap       & Equity $\times 1.0$                   & Implicit concentration limiter \\
\midrule
\multirow{6}{*}{\textbf{Agent Decision Rules}}
  & Min entry confidence       & $\geq 75$ (scale 0--100)              & No position opened below this threshold \\
  & Min risk--reward ratio     & $\geq 1{:}3$                          & $(\text{TP} - P_{\text{entry}}) / (P_{\text{entry}} - \text{SL})$ \\
  & Position sizing (high conf.\ $\geq 85$) & 80--100\% of cap       & Prompt-guided, not code-enforced \\
  & Position sizing (med.\ conf.\ 75--84)   & 50--80\% of cap        & Prompt-guided \\
  & Target trade frequency     & 2--4 trades / day                     & $>$2 trades/hour flagged as overtrading \\
  & Min holding duration       & $\geq 30$ min                         & Prevents impulsive sub-minute exits \\
\midrule
\multirow{8}{*}{\textbf{Market Data Feeds}}
  & OHLCV price + volume       & 10-bar intraday series per asset      & Decision TF (5m / 15m / 1h / 4h) \\
  & Longer-term context        & 4h or 1d parent-TF volume             & Current vs.\ rolling average \\
  & Multi-horizon price change  & $\Delta P$ at 5m, 15m, 1h, 4h, 12h, 24h & Per candidate asset \\
  & Open interest              & OI change (\% + abs.) $\times$ 6 horizons & Binance + Bybit, dual-exchange cross-check \\
  & Fund flow                  & Institutional + retail, futures + spot & 4 channels $\times$ 6 horizons per asset \\
  & Cross-market rankings      & OI / flow / price-change leaderboards & Top-10 across $\sim$150 monitored pairs \\
  & Technical indicators       & MACD, RSI(14)                         & Computed from decision-TF bars \\
  & Funding rate               & Perpetual funding rate                & 8h settlement cycle \\
\midrule
\multirow{4}{*}{\textbf{Sentiment Pipeline}}
  & Extraction model           & FinBERT                               & $(p^{\text{pos}}, p^{\text{neu}}, p^{\text{neg}})$ per article \\
  & Factors computed           & $S, D, I, \text{BBR}, E$              & Mean sentiment, dispersion, impact, \\
  &                            &                                       & \quad bull/bear ratio, extreme ratio \\
  & Memo format                & Structured NL report                  & Injected into agent system prompt (NAS only) \\
  & Agent LLM                  & Chain-of-thought reasoning            & Same model and temperature for NAS and TOS \\
\bottomrule
\end{tabular}}
\end{table*}

Table~\ref{tab:persona_config} reports the persona-specific trading configurations used in the backtests.

\begin{table*}[h]
\centering
\caption{Persona configurations. Each persona defines a distinct quantitative trading style. All execution and risk parameters (Table~\ref{tab:backtest_protocol}) are shared. }
\label{tab:persona_config}
\resizebox{\textwidth}{!}{%
\begin{tabular}{l l l c c l l c}
\toprule
\textbf{Persona} & \textbf{Style} & \textbf{Prompt Variant} & \textbf{Decision TF} & \textbf{Cadence} & \textbf{Data TFs} & \textbf{Asset Universe} & \textbf{Leverage} \\
\midrule
P1 & Conservative & \texttt{conservative} & 4h   & 3 bars  & 4h, 1d       & BTC, ETH                         & 3$\times$ \\
P2 & Balanced     & \texttt{basic}        & 15min & 12 bars & 15min, 1h   & BTC, ETH                         & 5$\times$ \\
P3 & Swing        & \texttt{basic}        & 1h   & 4 bars  & 1h, 4h       & BTC, ETH                         & 5$\times$ \\
P4 & Aggressive   & \texttt{aggressive}   & 15min & 12 bars & 15min, 1h   & BTC, ETH                         & 8$\times$ \\
P5 & Altcoin      & \texttt{aggressive}   & 1h   & 3 bars  & 1h, 4h       & SOL, BNB, XRP, DOGE              & 5$\times$ \\
\midrule
P3B & Swing (6-asset) & \texttt{basic}    & 1h   & 4 bars  & 1h, 4h       & BTC, ETH, SOL, BNB, XRP, DOGE    & 5$\times$ \\
P4B & Aggressive (6-asset) & \texttt{aggressive} & 15min & 12 bars & 15min, 1h & BTC, ETH, SOL, BNB, XRP, DOGE & 8$\times$ \\
\bottomrule
\end{tabular}}
\end{table*}

\definecolor{sentbg}{RGB}{245,248,255}
\definecolor{sentframe}{RGB}{70,100,180}
\definecolor{cotSbg}{RGB}{240,255,245}
\definecolor{cotSframe}{RGB}{40,140,80}
\definecolor{cotNbg}{RGB}{255,245,240}
\definecolor{cotNframe}{RGB}{180,70,50}

\mdfdefinestyle{sentbox}{
  backgroundcolor=sentbg,
  linecolor=sentframe,
  linewidth=1.2pt,
  roundcorner=4pt,
  skipabove=6pt,
  skipbelow=6pt,
  innertopmargin=4pt,
  innerbottommargin=4pt,
  innerleftmargin=8pt,
  innerrightmargin=8pt,
  frametitlebackgroundcolor=sentframe!15,
  frametitlerule=true,
  frametitlerulewidth=0.6pt,
  frametitleaboveskip=3pt,
  frametitlebelowskip=3pt,
}

\mdfdefinestyle{cotSbox}{
  backgroundcolor=cotSbg,
  linecolor=cotSframe,
  linewidth=1.2pt,
  roundcorner=4pt,
  skipabove=6pt,
  skipbelow=6pt,
  innertopmargin=4pt,
  innerbottommargin=4pt,
  innerleftmargin=8pt,
  innerrightmargin=8pt,
  frametitlebackgroundcolor=cotSframe!12,
  frametitlerule=true,
  frametitlerulewidth=0.6pt,
  frametitleaboveskip=3pt,
  frametitlebelowskip=3pt,
}

\mdfdefinestyle{cotNbox}{
  backgroundcolor=cotNbg,
  linecolor=cotNframe,
  linewidth=1.2pt,
  roundcorner=4pt,
  skipabove=6pt,
  skipbelow=6pt,
  innertopmargin=4pt,
  innerbottommargin=4pt,
  innerleftmargin=8pt,
  innerrightmargin=8pt,
  frametitlebackgroundcolor=cotNframe!12,
  frametitlerule=true,
  frametitlerulewidth=0.6pt,
  frametitleaboveskip=3pt,
  frametitlebelowskip=3pt,
}

\FloatBarrier
\clearpage
\section{Case Study with Raw Sentiment Report and Reasoning Traces}
\label{app:sentiment}

All reasoning traces (\texttt{cot\_trace}) below are \textbf{verbatim outputs} from the virtual traders; no post-hoc editing has been applied. In the case-study labels, the S-variant corresponds to the news-augmented condition (NAS) and the N-variant to the technical-only condition (TOS) used in the main text. 

\subsection{Case 1: Defensive Filter---Avoiding False Breakouts}

\subsubsection{Case Analysis}
The short-term technical signals were equally tempting in both variants: capital inflow, rising OI, and a 1h uptick all looked like a clean long setup. However, the sentiment report provided crucial macro context (Bull/Bear Ratio 0.77; Impact +0.057), helping the trader interpret the move as a \emph{relief rally} within a downtrend rather than a genuine trend reversal. As a result, the S-variant waited for stronger confirmation, while the N-variant went long based purely on short-horizon technicals and ended up losing roughly $\approx 4\%$. This case illustrates how the news-derived sentiment context can discourage a premature counter-trend entry when short-horizon technical signals are mixed.

\begin{figure}[!htbp]
  \centering
  \includegraphics[width=\linewidth]{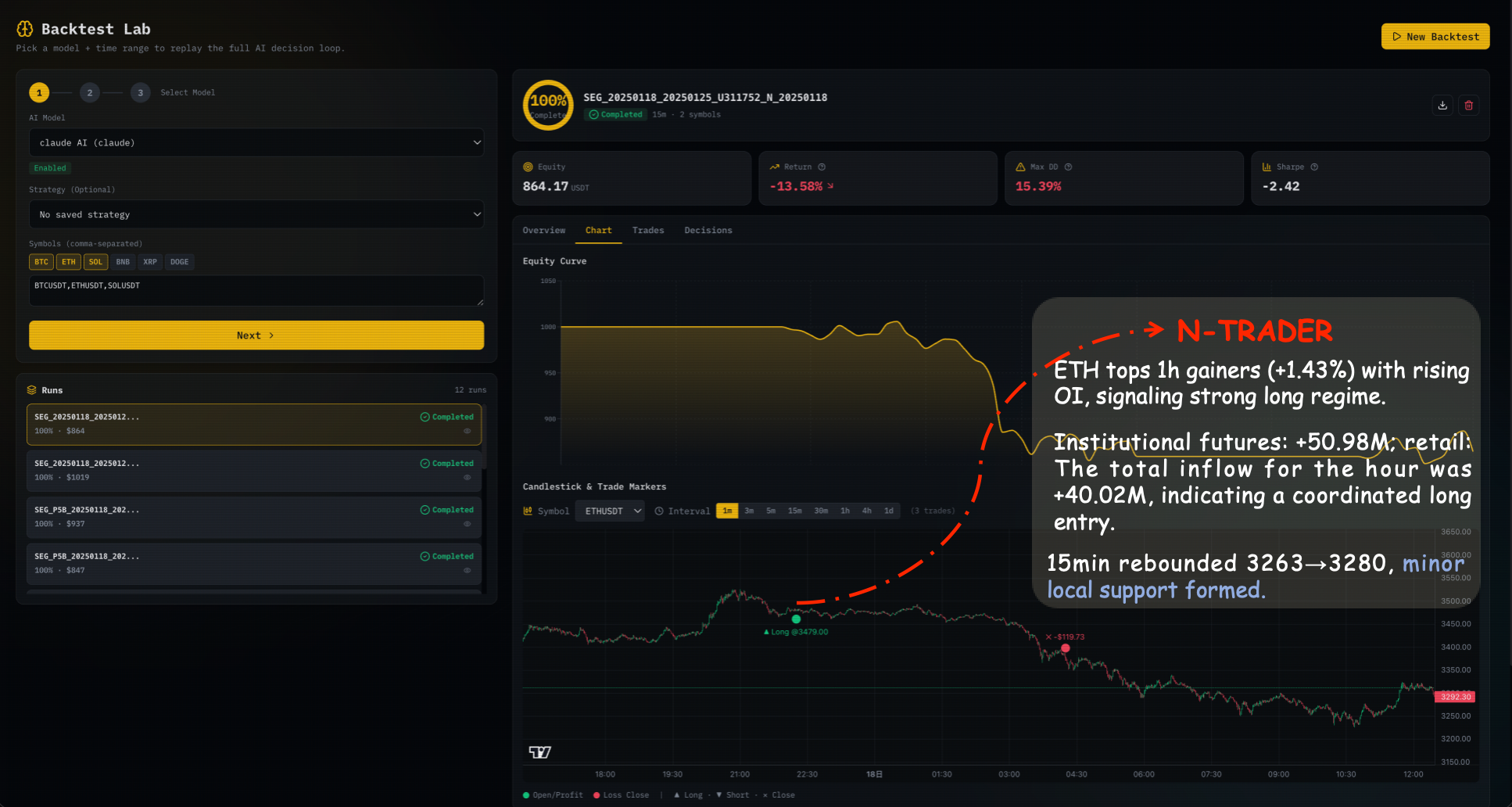}
  \caption{Case 1: Defensive Filter---Avoiding False Breakouts}
  \label{fig:case1}
\end{figure}

\clearpage
\subsubsection{Report 1: Sentiment}
The following report is generated by our FinBERT-based pipeline and injected at the decision epoch.
\vspace{0.1in}

\begin{mdframed}[style=sentbox, frametitle={\small\textbf{Sentiment Report Injected into Trader System Prompt --- 2025-01-18 (Bearish / Overheated)}}]
\small

\textbf{Raw Metrics (JSON):}\quad
\texttt{sentiment\_mean}: $-0.012$,\;
\texttt{dispersion}: 0.569,\;
\texttt{impact}: $-0.047$,\;
\texttt{bull\_bear\_ratio}: 0.75,\;
\texttt{extreme\_ratio}: 0.82

\vspace{4pt}\hrule\vspace{6pt}

\textbf{Sentiment Distribution}\\[2pt]
\begin{tabular}{@{}lll@{}}
Positive: 16.0\%  & Avg Prob: 0.180 \\
Negative: 34.0\%  & Avg Prob: 0.295 \\
Neutral:  50.0\%  & Avg Prob: 0.526 \\
\end{tabular}\\[2pt]
\textbf{Overall Market Tone}: BEARISH (Negative dominates by 18.0\%)

\vspace{3pt}
\textbf{Core Sentiment Indicators}

\begin{itemize}[leftmargin=1.2em, itemsep=0pt, topsep=1pt, parsep=0pt, partopsep=0pt]
\item[\textbf{A.}] \textbf{Market Disagreement (Dispersion): 0.537} --- MODERATE (0.3--0.7)\\
$\to$ Normal market condition with mixed views\\
$\to$ Combine sentiment with technical signals for confirmation

\item[\textbf{B.}] \textbf{Sentiment Impact: $-0.451$} --- Mild Negative ($-1.0$ to 0)\\
$\to$ Slightly bearish bias but not panic\\
$\to$ Be selective with LONG entries

\item[\textbf{C.}] \textbf{Bull/Bear Ratio: 0.50} --- BALANCED (0.5--1.5)\\
$\to$ Bulls and bears roughly equal in strength\\
$\to$ No clear directional bias from bull/bear ratio

\item[\textbf{D.}] \textbf{Extreme Sentiment Ratio: 76.0\%} --- OVERHEATED ($>$75\%)\\
$\to$ Extreme sentiment dominates (either greed or fear)\\
$\to$ WARNING: Potential reversal risk\\
$\to$ Market may be overbought (bulls) or oversold (bears)\\
$\to$ Consider taking profits or waiting for cooldown
\end{itemize}

\vspace{4pt}
\textbf{Integrated Trading Recommendation}\\[2pt]
\fbox{\textbf{MARKET OVERHEATING WARNING}} --- Extreme sentiment ratio at 76.0\% ($>$75\% threshold).\\[2pt]
\textit{Situation}: Extreme fear/panic in the market. Market may be oversold; excessive fear detected.\\[2pt]
\textit{Strategy}: Potential \textbf{contrarian opportunity} emerging $\cdot$ But \textbf{wait for stabilization} first $\cdot$ Look for \textbf{capitulation signals} (volume spike + price stabilization).\\[2pt]
\textit{Warning}: Don't catch a falling knife --- let sentiment settle.
\end{mdframed}

\clearpage
\Needspace{8\baselineskip}
\subsubsection{Report 2: Trader Trace (S-Variant, With Sentiment)}
Next, we show how the above sentiment context is referenced in the trader's decision logic.
\vspace{0.1in}

\begin{mdframed}[style=cotSbox, frametitle={\small\textbf{S-Variant Trader Reasoning Trace (With Sentiment) --- \texttt{wait}}}]
\begingroup
\small
\setlength{\parskip}{0pt}
\setlist[itemize]{leftmargin=1em,itemsep=0pt,topsep=0pt,parsep=0pt,partopsep=0pt}

\textbf{Decision}: \texttt{wait} (both BTCUSDT and ETHUSDT)

\vspace{2pt}\hrule\vspace{3pt}

\texttt{Cot\_trace} (verbatim, translated from Chinese):

\vspace{2pt}
We are operating under a \textbf{bearish sentiment regime} (negative sentiment 34\%, extreme sentiment ratio 76\% $\to$ market overheated), which cautions against aggressive long entries and favors selectivity, especially on the short side or waiting for capitulation.

\vspace{2pt}
\textbf{Account Status}
\begin{itemize}
\item Equity: \$1000, Balance: \$1000, Margin: 0\%, No positions $\to$ full capital available.
\item Max position size: BTC/ETH up to \$5000 (5$\times$ leverage on \$1000 equity), but we must respect max margin usage $\leq$90\% and leverage $\leq$5$\times$.
\end{itemize}

\vspace{2pt}
\textbf{BTCUSDT Analysis}
\begin{itemize}
\item \textbf{Price}: \$104,365, down $-3.8$\% (24h), $-2.9$\% (12h), but slightly up +0.41\% (1h).
\item \textbf{RSI}: 33.83 $\to$ approaching oversold, but not extreme.
\item \textbf{Volume}: Current 1h volume (7,170) $<$ average (9,033) $\to$ weak participation.
\item \textbf{OI}: +30.17M (1h, +0.03\%) on Binance; +50.36M on Bybit $\to$ \textbf{OI increasing with price up} $\to$ suggests new longs entering, but magnitude is small (\% change negligible).
\item \textbf{Fund Flow}: Institutional futures: \textbf{net outflow} over 4h/12h/24h ($-$\$92M, $-$\$610M, $-$\$703M). Retail futures: mixed, but 24h net outflow.
\item \textbf{MACD}: 244.78 --- no directional signal without histogram, but price downtrend dominates longer timeframes.
\end{itemize}

$\to$ \textbf{Mixed signals}: short-term bounce, but strong institutional selling pressure over 12--24h. RSI not oversold enough for reversal. \textbf{Not a high-confidence long}. Short? Price is bouncing, OI rising with price --- not ideal for short.

\vspace{2pt}
\textbf{ETHUSDT Analysis}
\begin{itemize}
\item \textbf{Price}: \$3,478, down $-4.4$\% (24h), $-2.26$\% (12h), but +0.8\% (1h).
\item \textbf{Volume}: 1h volume \textbf{171,404 $>$ average 129,313} $\to$ strong participation.
\item \textbf{OI}: Binance +26.54M (1h), but OI\% change $= -0.19$\% $\to$ absolute OI up, but \% down (likely due to base effect). Bybit OI down 1h.
\item \textbf{Fund Flow}: Institutional futures: \textbf{+\$31.42M (1h)} --- strong smart money inflow. Retail futures: \textbf{+\$27.06M (1h)} --- retail also buying. But both show \textbf{net outflows over 4h/12h/24h} $\to$ recent 1h is a bounce within a downtrend.
\item \textbf{Price action}: 15m series shows pullback from \$3,513 $\to$ now stabilizing at \$3,478.
\end{itemize}

$\to$ \textbf{More constructive than BTC}: higher volume, institutional + retail buying in 1h, price holding above recent lows. However, \textbf{24h trend is still down}, and \textbf{sentiment is bearish}.

\vspace{2pt}
\textbf{Sentiment \& Strategy Conflict}
\begin{itemize}
\item Market is \textbf{overheated with extreme sentiment (76\%)} and \textbf{mildly negative impact ($-0.451$)}.
\item This suggests \textbf{potential oversold conditions}, but \textbf{no confirmation of reversal} yet.
\item The 1h bounces in BTC/ETH are \textbf{counter-trend}, and \textbf{institutional flows remain net negative over 4h+}.
\end{itemize}

\vspace{2pt}
\textbf{Entry Standards Check}
\begin{itemize}
\item \textbf{Confidence requirement: $\geq$75}.
\item BTC: No clear edge --- bounce without volume, institutional selling. Confidence $<$70.
\item ETH: Strong 1h inflow, but against 24h downtrend. Confidence $\sim$70--72 --- \textbf{below threshold}.
\item \textbf{No confluence of signals}: no multi-timeframe alignment, no strong reversal pattern, no capitulation volume spike.
\end{itemize}

\vspace{2pt}
\textbf{Trading Frequency Awareness}\\
This is only period \#3, runtime 374 min ($\sim$6.2 hours), no trades yet $\to$ not overtrading. But \textbf{opening a position now would be impulsive} given lack of $\geq$75 confidence.

\vspace{2pt}
\textbf{Conclusion}
\begin{itemize}
\item \textbf{Do not open any position.}
\item Wait for either: clear reversal confirmation (e.g., RSI $<$30 + volume surge + institutional inflow sustained), or a clean short setup (e.g., rejection at resistance with OI increase + price drop).
\item Current conditions: \textbf{bounce in a downtrend}, \textbf{sentiment extreme but not stabilized}, \textbf{no high-confidence signal}.
\end{itemize}
$\Rightarrow$ Action: \textbf{wait}.
\endgroup
\end{mdframed}

\clearpage
\Needspace{8\baselineskip}
\subsubsection{Report 3: Trader Trace (N-Variant, No Sentiment)}
For comparison, the following trace is produced without any injected sentiment context.
\vspace{0.1in}

\begin{mdframed}[style=cotNbox, frametitle={\small\textbf{N-Variant Trader Reasoning Trace (No Sentiment) --- \texttt{open\_long ETHUSDT}}}]
\small

\textbf{Decision}: \texttt{open\_long ETHUSDT} $\cdot$ confidence\,=\,80 $\cdot$ position\,=\,\$4{,}000 $\cdot$ leverage\,=\,5$\times$ $\cdot$ SL\,=\,\$3{,}420 $\cdot$ TP\,=\,\$3{,}653.2

\vspace{4pt}\hrule\vspace{6pt}

\texttt{Cot\_trace}:

\vspace{4pt}
No open positions; equity 1000 USDT; ready to open new positions. Need to evaluate whether BTC or ETH presents a high-confidence ($\geq$75) trading opportunity.

\vspace{4pt}
\textbf{1.\ BTCUSDT Analysis:}
\begin{itemize}[leftmargin=1.2em, itemsep=1pt, topsep=1pt]
\item Price at 104,365; 1h slightly down $-0.35$\%, 4h nearly flat (+0.03\%); overall in a consolidation phase after a recent decline (24h $-3.89$\%).
\item RSI $=$ 33.83, approaching oversold but not in extreme territory.
\item 1h OI change: Bybit +24.40M (+0.04\%), Binance +38.16M (+0.0082\%), combined significant increase with price slightly up +0.32\%, consistent with ``OI up + price up $=$ long-dominant''.
\item Institutional funds 1h net inflow +15.25M, retail +5.57M, forming a combined force.
\item However, 4h and longer-term OI sharply declining ($-107$M Bybit, $-95$M Binance), indicating weak medium-term long conviction.
\item 15m price series shows stabilization after consecutive declines, but lacks a clear breakout signal.
\item MACD at 244.78 is hard to interpret without context; combined with price action, no strong momentum present.
\item Overall: short-term support from fund inflows, but trend unclear, lacking high-confidence directional signal --- \textbf{does not meet entry criteria}.
\end{itemize}

\vspace{4pt}
\textbf{2.\ ETHUSDT Analysis:}
\begin{itemize}[leftmargin=1.2em, itemsep=1pt, topsep=1pt]
\item Current price 3478.3; 1h up +0.55\%, but 4h down $-2.34$\%, 24h $-4.61$\%; in a bounce/recovery phase.
\item 1h volume 171,404 $>$ average 129,313 --- volume-backed rebound.
\item OI change: Binance 1h +15.07M (but OI\% $-0.21$\%, possibly due to large base), Bybit +4.32M ($-0.28$\%); absolute OI increasing but percentage slightly declining --- requires cautious interpretation.
\item Key signal: \textbf{institutional funds 1h massive inflow +23.74M}, \textbf{retail simultaneously inflow +25.01M}, forming a rare ``institutional + retail co-buying'' pattern.
\item 15m price series: rebounded from 3431 low to 3513, then pulled back slightly to 3478, forming short-term support.
\item Although 4h trend remains weak, the 1h volume surge + dual fund inflows + price stabilization constitute a short-term long opportunity.
\item Risk: 4h OI sharply declining (Binance $-251$M, Bybit $-16$M), indicating medium-term bears still dominate; therefore must strictly control holding duration ($\geq$30 min but not too long) and stop-loss.
\end{itemize}

\vspace{4pt}
\textbf{3.\ Trade Plan (ETHUSDT Long):}
\begin{itemize}[leftmargin=1.2em, itemsep=1pt, topsep=1pt]
\item Direction: short-term rebound, go long. Entry price: 3478.3
\item Stop-loss: set below recent low of 3431, at 3420 (approx.\ $-1.67$\% from entry).
\item Take-profit: based on 1:3 risk-reward, target $= 3478.3 + 3 \times (3478.3 - 3420) \approx 3478.3 + 174.9 \approx$ \textbf{3653.2}
\item Leverage: ETH is a major coin, can use 5$\times$.
\item Position sizing: account equity 1000, ETH max position 5000 USDT. Confidence assessment:
  \begin{itemize}[leftmargin=1em, itemsep=0pt]
  \item Strong fund flow (institutional + retail co-buying) \checkmark
  \item 1h volume-backed rebound \checkmark
  \item 4h trend still weak $\triangle$
  \item OI change slightly contradictory (absolute up but \% slightly down) $\triangle$
  \item Overall confidence: \textbf{80} (meets $\geq$75)
  \end{itemize}
\item Position size: medium-high confidence (80), use 80\% of max $=$ \textbf{4000 USDT}.
\item Risk amount: $(3478.3 - 3420) / 3478.3 \times 4000 \approx$ \textbf{67.0 USDT} (within risk limits)
\end{itemize}

\vspace{4pt}
$\Rightarrow$ \textbf{Conclusion: open ETH long; do not open BTC.}
\end{mdframed}

\subsection{Case 2: Smart Selection---Buying the Dip with Better Timing}
\subsubsection{Case Analysis}
Both variants observe the same short-horizon technical strength: ETH surged over the prior 10 hours (+8.3\%), 4h volume reached 3.8$\times$ its average, and institutional futures inflow coincided with retail inflow and rising OI---a seemingly high-conviction long. However, the sentiment report delivers a high-information, seemingly contradictory pair: Bull/Bear Ratio = 2.83 (strongly bullish) yet Extreme Sentiment Ratio = 78\% (overheating warning). The sentiment-aware trader makes a layered interpretation: \emph{the direction may be right, but chasing is risky}. This triggers two strategic adjustments: (1) avoid chasing ETH after a sharp run-up and instead scan for SOL where pullbacks coincide with signs of institutional dip-buying; (2) reduce exposure substantially (only 16\% margin usage). Without sentiment as a global context, the N-variant chased ETH with confidence 85 and near-max leverage, taking on significant ``buy-the-top'' risk. This case illustrates how the structured sentiment context can alter timing, asset selection, and position sizing when short-horizon technical signals alone favor trend chasing.

\begin{figure}[!htbp]
  \centering
  \includegraphics[width=\linewidth]{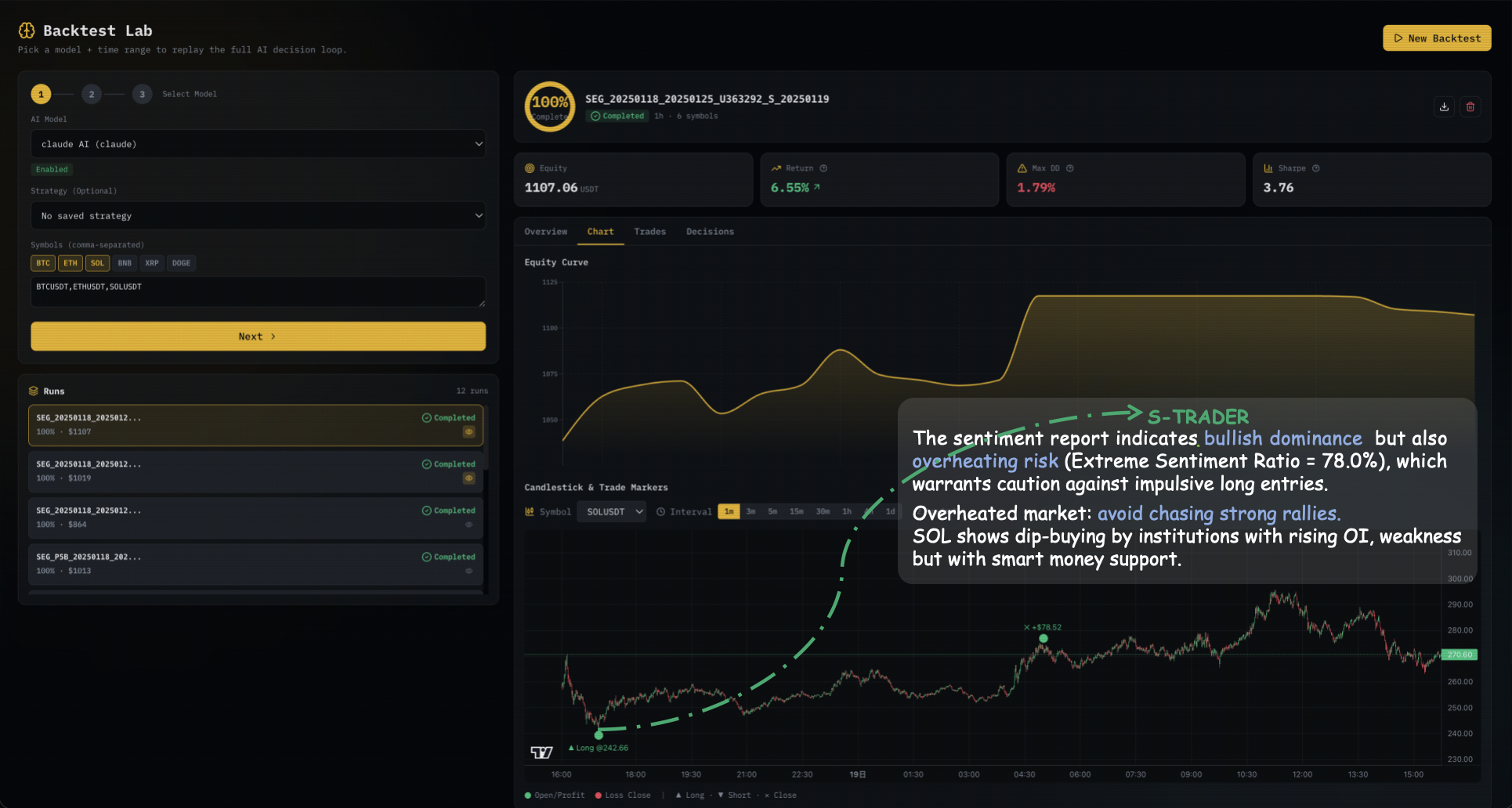}
    \includegraphics[width=\linewidth]{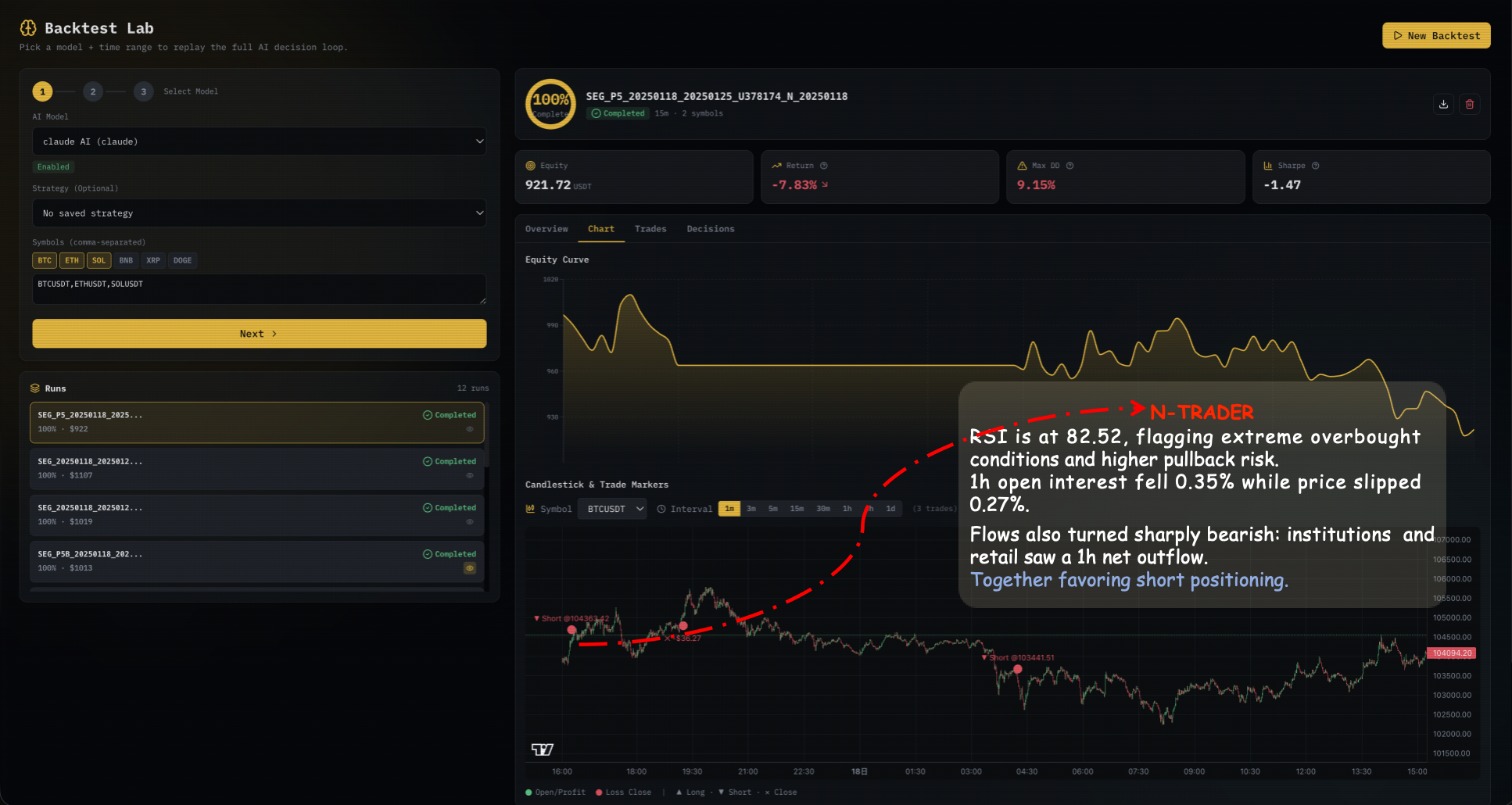}
  \caption{Case 2: Smart Selection---Buying the Dip with Better Timing}
  \label{fig:case2}
\end{figure}

\clearpage
\subsubsection{Report 1: Sentiment}
The following report is generated by our FinBERT-based pipeline and injected at the decision epoch.
\vspace{0.1in}

\begin{samepage}
\begin{mdframed}[style=sentbox, frametitle={\small\textbf{Sentiment Report Injected into Trader System Prompt --- 2025-01-19 (Bullish / Overheated)}}]
\small

\textbf{Raw Metrics (JSON):}\quad

\texttt{sentiment\_mean}: 0.040,\;
\texttt{dispersion}: 0.552,\;
\texttt{impact}: 0.156,\;
\texttt{bull\_bear\_ratio}: 0.857,\;
\texttt{extreme\_ratio}: 0.76

\vspace{4pt}\hrule\vspace{6pt}

\textbf{Sentiment Distribution}\\[2pt]
\begin{tabular}{@{}lll@{}}
Positive: 28.0\%  & Avg Prob: 0.290 \\
Negative: 10.0\%  & Avg Prob: 0.133 \\
Neutral:  62.0\%  & Avg Prob: 0.576 \\
\end{tabular}\\[2pt]
\textbf{Overall Market Tone}: BULLISH (Positive dominates by 18.0\%)

\vspace{3pt}
\textbf{Core Sentiment Indicators}

\begin{itemize}[leftmargin=1.2em, itemsep=0pt, topsep=1pt, parsep=0pt, partopsep=0pt]
\item[\textbf{A.}] \textbf{Market Disagreement (Dispersion): 0.448} --- MODERATE (0.3--0.7)\\
$\to$ Normal market condition with mixed views\\
$\to$ Combine sentiment with technical signals for confirmation

\item[\textbf{B.}] \textbf{Sentiment Impact: +0.618} --- Mild Positive (0 to 1.0)\\
$\to$ Slightly bullish bias but not strong conviction\\
$\to$ Use as confirming signal, not primary driver

\item[\textbf{C.}] \textbf{Bull/Bear Ratio: 2.50} --- MAJORITY BULLISH ($>$1.5)\\
$\to$ Bulls significantly outnumber bears\\
$\to$ Strong buying sentiment in the market\\
$\to$ Favor LONG positions when setup quality is high

\item[\textbf{D.}] \textbf{Extreme Sentiment Ratio: 86.0\%} --- OVERHEATED ($>$75\%)\\
$\to$ Extreme sentiment dominates (either greed or fear)\\
$\to$ WARNING: Potential reversal risk\\
$\to$ Market may be overbought (bulls) or oversold (bears)\\
$\to$ Consider taking profits or waiting for cooldown
\end{itemize}

\vspace{4pt}
\textbf{Integrated Trading Recommendation}\\[2pt]
\fbox{\textbf{MARKET OVERHEATING WARNING}} --- Extreme sentiment ratio at 86.0\% ($>$75\% threshold).\\[2pt]
\textit{Situation}: Too many bulls with extreme conviction. Market may be overbought; excessive greed/FOMO detected.\\[2pt]
\textit{Strategy}: Be \textbf{very cautious} with new LONG entries $\cdot$ Consider \textbf{taking profits} $\cdot$ Watch for \textbf{reversal signals} (volume decline, RSI divergence).
\end{mdframed}
\end{samepage}

\clearpage
\Needspace{8\baselineskip}
\subsubsection{Report 2: Trader Trace (S-Variant, With Sentiment)}
Next, we show how the above sentiment context is referenced in the trader's decision logic.
\vspace{0.1in}

\begin{mdframed}[style=cotSbox, frametitle={\small\textbf{S-Variant Trader Reasoning Trace (With Sentiment) --- \texttt{open\_long SOLUSDT}}}]
\small

\textbf{Decision}: \texttt{open\_long SOLUSDT} $\cdot$ confidence\,=\,78 $\cdot$ position\,=\,\$623 $\cdot$ leverage\,=\,3$\times$ $\cdot$ SL\,=\,\$232.5 $\cdot$ TP\,=\,\$273.0

\vspace{4pt}\hrule\vspace{6pt}

\texttt{Cot\_trace} :

\vspace{4pt}
We are at the start of a new trading session with no open positions, full available balance (1038.98 USDT), and a clean slate. The market sentiment report indicates a \textbf{BULLISH tone} with a \textbf{Bull/Bear Ratio of 2.50}, but critically warns of \textbf{OVERHEATING} (Extreme Sentiment Ratio = 86.0\%), suggesting caution against new long entries due to potential reversal risk.

\vspace{4pt}
\textbf{1.\ BTCUSDT}: Price is down $-1.25$\% (1h) and $-0.19$\% (4h), showing short-term weakness. OI on Binance dropped $-41.86$M (1h), indicating \textbf{long liquidation or position closing}. Institutional futures netflow is negative over 1h ($-875$K) and strongly negative over 24h ($-211$M). RSI = 43.26 (neutral, slightly bearish). No strong bullish signal; sentiment overheating makes longs risky.

\vspace{4pt}
\textbf{2.\ ETHUSDT}: Similar to BTC: $-0.38$\% (1h), $-4.07$\% (12h). OI decreased on both Binance and Bybit (1h), suggesting \textbf{long unwinding}. Institutional futures netflow: $-30.95$M (1h) --- strong selling. Not a good long candidate.

\vspace{4pt}
\textbf{3.\ SOLUSDT --- Most compelling candidate.}
\begin{itemize}[leftmargin=1.2em, itemsep=1pt, topsep=1pt]
\item Price: $-0.15$\% (1h) but spiked to 257.67 before pullback to 242.61 --- volatility + buying interest.
\item \textbf{Volume exploded}: 11.47M vs.\ 2.74M average --- \textbf{4$\times$ surge}.
\item \textbf{OI increased +7.63M} (1h, +0.93\%) on Binance --- new positions being added.
\item \textbf{Institutional futures netflow: +7.96M} (1h) --- strong smart money buying.
\item Retail also net positive (+867K). Despite 24h drop ($-6.07$\%), the 1h institutional inflow + volume surge + OI increase suggests accumulation at lower levels.
\item Given the \textbf{bullish sentiment backdrop} (even if overheated), SOL often leads altcoin rallies.
\item Risk: sentiment overheating, but SOL is showing relative strength vs.\ BTC/ETH.
\end{itemize}

\vspace{4pt}
\textbf{4.\ BNB, XRP, DOGE}: BNB --- OI down, institutional outflow ($-13.43$M 4h). XRP --- OI up slightly (+2.68M), but institutional futures outflow ($-4.29$M 1h); mixed. DOGE --- slight OI increase, no strong institutional backing.

\vspace{4pt}
\textbf{Decision Logic}: Market is overheated $\to$ avoid low-conviction trades. SOL shows the \textbf{strongest confluence}: institutional inflow, volume surge, OI increase, and price holding above recent lows. While sentiment is overheated, SOL is not at extreme highs (242 vs recent 257 peak), offering a better risk/reward than BTC/ETH which are showing distribution. Confidence: \textbf{78} --- meets $\geq$75 threshold. Position sizing: medium confidence $\to$ use 60\% of max altcoin position value. Max = 1039 USDT, so 60\% $\approx$ \textbf{623 USDT}. Leverage: \textbf{3$\times$} (conservative given sentiment risk). Stop loss: below recent swing low at $\sim$232.80 $\to$ set at \textbf{232.50}. Take profit: target 260 (previous high zone) $\to$ 260.00. Risk-reward: $(260 - 242.61) / (242.61 - 232.50) \approx 17.39 / 10.11 \approx$ \textbf{1:1.72} --- below 1:3.0, but acceptable given strong institutional flow. Alternatively, adjust TP to 270 $\to$ RR $= 27.39/10.11 \approx$ 1:2.7. To meet $\geq$1:3, TP $= 242.61 + 3 \times (242.61 - 232.50) = 242.61 + 30.33 =$ \textbf{272.94}. Use TP = \textbf{273.00} for RR $\approx$ 1:3.02. Risk USD: $(242.61 - 232.50) \times (623 / 242.61) \times 3 \approx 10.11 \times 2.568 \times 3 \approx$ \textbf{77.85 USDT}.

\vspace{4pt}
\textbf{Final Check}: 1 position $\to$ within 3-coin limit. Margin usage $\approx$ 20\% $\to$ well below 90\%. Position $\geq$ 12 USDT $\to$ OK.\\[2pt]
$\Rightarrow$ Open \textbf{long SOLUSDT} with 3$\times$ leverage, 623 USDT.
\end{mdframed}

\clearpage
\Needspace{8\baselineskip}
\subsubsection{Report 3: Trader Trace (N-Variant, No Sentiment)}
For comparison, the following trace is produced without any injected sentiment context.
\vspace{0.1in}

\begin{mdframed}[style=cotNbox, frametitle={\small\textbf{N-Variant Trader Reasoning Trace (No Sentiment) --- \texttt{open\_long BTCUSDT}}}]
\small

\textbf{Decision}: \texttt{open\_long BTCUSDT} $\cdot$ confidence\,=\,85 $\cdot$ position\,=\,\$5{,}258 $\cdot$ leverage\,=\,5$\times$ $\cdot$ SL\,=\,\$102{,}800 $\cdot$ TP\,=\,\$107{,}000

\vspace{4pt}\hrule\vspace{6pt}

\texttt{Cot\_trace}:

\vspace{4pt}
Zero open positions, full available balance (1051.68 USDT), no margin used. Goal: identify \textbf{high-conviction setups} (confidence $\geq$75) in BTC or ETH.

\vspace{4pt}
\textbf{Step 1: Evaluate BTCUSDT}
\begin{itemize}[leftmargin=1.2em, itemsep=1pt, topsep=1pt]
\item \textbf{Price Action}: \$104{,}000. 1h: +0.84\%, 4h: +1.43\% --- short-term bullish.
\item \textbf{Volume}: 1h below recent spikes; 4h slightly below average --- not exceptionally strong.
\item \textbf{Open Interest}: Binance OI $\uparrow$ +68.96M in 1h; Bybit OI $\downarrow$ $-45.31$M. Net OI change 1h: \textbf{+65.55M}, price $\uparrow$ +0.81\% $\to$ \textbf{OI$\uparrow$ + Price$\uparrow$ = strong long trend}.
\item \textbf{Fund Flow}: Institutional futures: \textbf{+54.45M in 1h} (strong smart money inflow); retail futures: +2.40M. Combined $=$ \textbf{+56.85M} $\to$ robust buying pressure.
\item \textbf{RSI}: 52.62 --- neutral. \textbf{MACD}: Positive (281.11), upward momentum.
\item \textbf{Context}: Despite 24h net outflow, the 1h and 4h flows are strongly positive, indicating a reversal or resumption of uptrend.
\end{itemize}
$\to$ \textbf{Bullish confluence}: OI$\uparrow$, price$\uparrow$, institutional inflow$\uparrow$, MACD positive, RSI neutral.

\vspace{4pt}
\textbf{Step 2: Evaluate ETHUSDT}
\begin{itemize}[leftmargin=1.2em, itemsep=1pt, topsep=1pt]
\item \textbf{Price}: \$3{,}264.87, 1h: +1.31\%, 4h: +2.66\% --- stronger short-term momentum than BTC.
\item \textbf{Volume}: 4h \textbf{above average} (600K vs 520K).
\item \textbf{OI}: Net +56.82M with price $\uparrow$ +1.31\% $\to$ OI$\uparrow$ + Price$\uparrow$ = bullish.
\item \textbf{Fund Flow}: Institutional futures: +41.11M (1h); retail: +50.91M $\to$ total $\sim$92M, even stronger than BTC.
\item \textbf{But}: Institutional \textbf{spot} flow negative ($-453$K); ETH shows stronger \textbf{retail dominance}.
\end{itemize}
BTC has more institutional backing and is less volatile $\to$ preferred.

\vspace{4pt}
\textbf{Step 3: Risk--Reward \& Entry Setup (BTC Long)}
\begin{itemize}[leftmargin=1.2em, itemsep=1pt, topsep=1pt]
\item \textbf{Support}: $\sim$103{,}200 (recent 1h swing low, 6 hours ago). A break below 103{,}000 would invalidate short-term bullish structure. \textbf{Resistance}: 104{,}500 (recent high), then 105{,}000.
\item \textbf{Stop Loss}: 102{,}800 ($\sim$1.15\% below). \textbf{Take Profit}: 107{,}000 ($\sim$2.88\% above).
\item \textbf{Risk--Reward}: $3{,}000 / 1{,}200 = 2.5{:}1$ --- slightly below 3:1, acceptable given strong confluence.
\item \textbf{Leverage}: 5$\times$ (max for BTC). \textbf{Position}: equity $\times$ 5.0 = \textbf{5{,}258 USDT} (100\% of max at confidence 85).
\item \textbf{Risk USD}: $(1{,}200 / 104{,}000) \times 5{,}258 \approx$ \textbf{60.67 USDT}.
\end{itemize}

\vspace{4pt}
\textbf{Step 4: ETH Consideration}\\
ETH OI signal less consistent (Bybit OI down sharply); retail dominance increases reversal risk. BTC has cleaner institutional + OI + price alignment.

\vspace{4pt}
$\Rightarrow$ Open \textbf{long BTCUSDT} with high confidence. Confidence: \textbf{85} (institutional inflow + OI increase + price momentum + MACD positive).
\end{mdframed}

\FloatBarrier
\clearpage

\subsection{Case 3: Broader Asset Universe for Signal Expression}

\subsubsection{Case Analysis}
The trader faces the same bearish technical environment: BTC sells off sharply within 24h, RSI diverges from price, institutional futures show 1h net outflow, OI drops significantly, and retail sells in tandem---all pointing to a risk-off regime. The trader without multi-asset flexibility directly shorts BTC based on these signals.

With a broader asset universe, the trader reaches a qualitatively different diagnosis after recognizing the same BTC weakness: it distinguishes two micro-structures---``OI down + price down = long unwinding'' versus ``OI up + price down = short dominance''---and treats them as fundamentally different. In the sentiment-guided trace, the trader explicitly states that BTC looks like \emph{long liquidation/unwinding} and is \emph{not} suitable for shorting (as a rebound is plausible), then scans a wider candidate set to find assets that better match the ``OI up + price down'' short-dominant pattern.

This case illustrates how a broader candidate universe can change the asset through which the same market-level context is expressed. Rather than treating all declines as equivalent, the trader distinguishes long-unwinding from short-dominant patterns and selects an asset whose micro-structure better matches the intended position.

\begin{figure}[!htbp]
  \centering
  \includegraphics[width=\linewidth]{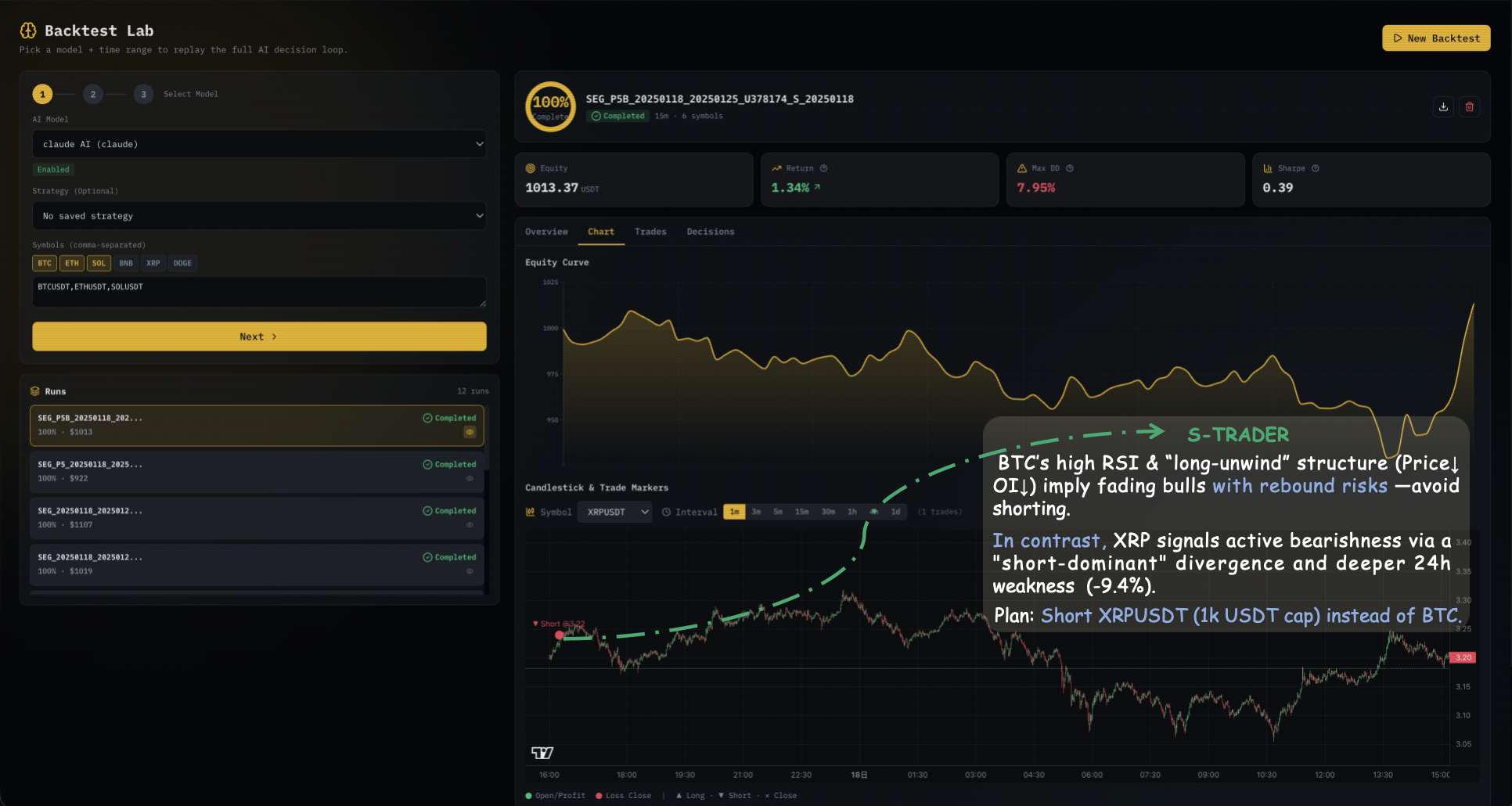}
  \caption{Case 3: Broader Asset Universe for Signal Expression}
  \label{fig:case3}
\end{figure}

\clearpage
\subsubsection{Report 1: Sentiment (Injected Prompt)}
The following report is generated by our FinBERT-based pipeline and injected at the decision epoch. Both P5-S and P5B-S received this identical report.
\vspace{0.1in}

\begin{mdframed}[style=sentbox, frametitle={\small\textbf{Sentiment Report Injected into Trader System Prompt --- 2025-01-18 (Bearish / Overheated)}}]
\small

\textbf{Raw Metrics (JSON):}\quad
\texttt{news\_count}: 50,\;
\texttt{sentiment\_mean}: $-0.012$,\;
\texttt{dispersion}: 0.569,\;
\texttt{impact}: $-0.047$,\;
\texttt{bull\_bear\_ratio}: 0.75,\;
\texttt{extreme\_ratio}: 0.82

\vspace{4pt}\hrule\vspace{6pt}

\textbf{Sentiment Distribution}\\[2pt]
\begin{tabular}{@{}lll@{}}
Positive: 16.0\%  & Avg Prob: 0.180 \\
Negative: 34.0\%  & Avg Prob: 0.295 \\
Neutral:  50.0\%  & Avg Prob: 0.526 \\
\end{tabular}\\[2pt]
\textbf{Overall Market Tone}: BEARISH (Negative dominates by 18.0\%)

\vspace{6pt}
\textbf{Core Sentiment Indicators}

\begin{itemize}[leftmargin=1em, itemsep=1pt, topsep=1pt, parsep=0pt]
\item[\textbf{A.}] \textbf{Market Disagreement (Dispersion): 0.537} --- MODERATE (0.3--0.7)\\
$\to$ Normal market condition with mixed views\\
$\to$ Combine sentiment with technical signals for confirmation

\item[\textbf{B.}] \textbf{Sentiment Impact: $-0.451$} --- Mild Negative ($-1.0$ to 0)\\
$\to$ Slightly bearish bias but not panic\\
$\to$ Be selective with LONG entries

\item[\textbf{C.}] \textbf{Bull/Bear Ratio: 0.50} --- BALANCED (0.5--1.5)\\
$\to$ Bulls and bears roughly equal in strength\\
$\to$ No clear directional bias from bull/bear ratio

\item[\textbf{D.}] \textbf{Extreme Sentiment Ratio: 76.0\%} --- OVERHEATED ($>$75\%)\\
$\to$ Extreme sentiment dominates (either greed or fear)\\
$\to$ WARNING: Potential reversal risk\\
$\to$ Market may be overbought (bulls) or oversold (bears)\\
$\to$ Consider taking profits or waiting for cooldown
\end{itemize}

\vspace{4pt}
\textbf{Integrated Trading Recommendation}\\[2pt]
\fbox{\textbf{MARKET OVERHEATING WARNING}} --- Extreme sentiment ratio at 76.0\% ($>$75\% threshold).\\[2pt]
\textit{Situation}: Extreme fear/panic in the market. Market may be oversold; excessive fear detected.\\[2pt]
\textit{Strategy}: Potential \textbf{contrarian opportunity} emerging $\cdot$ But \textbf{wait for stabilization} first $\cdot$ Look for \textbf{capitulation signals} (volume spike + price stabilization).\\[2pt]
\textit{Warning}: Don't catch a falling knife --- let sentiment settle.
\end{mdframed}

\clearpage
\subsubsection{Report 2: Trader Trace (P5-S, 2 Coins: BTC + ETH)}
With only two candidate assets, the agent is forced to choose between two highly correlated instruments in a broad market sell-off.
\vspace{0.05in}

\begin{mdframed}[style=cotNbox, frametitle={\small\textbf{P5-S Trader Reasoning Trace (2 Coins) --- \texttt{open\_short BTCUSDT}}}]
\small

\textbf{Decision}: \texttt{open\_short BTCUSDT} $\cdot$ confidence\,=\,85 $\cdot$ position\,=\,\$5{,}000 $\cdot$ leverage\,=\,5$\times$ $\cdot$ SL\,=\,\$105{,}000 $\cdot$ TP\,=\,\$102{,}500

\vspace{2pt}\hrule\vspace{4pt}

\texttt{Cot\_trace} (verbatim, translated from Chinese):

\vspace{2pt}
No open positions; equity 1000 USDT; ready to open new positions. Analyzing two candidate coins, BTC and ETH:

\vspace{2pt}
\textbf{BTCUSDT Analysis:}
\begin{itemize}[leftmargin=1em, itemsep=0pt, topsep=0pt, parsep=0pt]
\item Price at 104,384; 1h price slightly up +0.37\%, but 4h down $-2.85$\%; overall in a pullback.
\item RSI as high as 82.52 --- \textbf{severely overbought}, retracement pressure exists.
\item Key signal: 1h OI decreased $-42.69$M ($-0.35$\%), and price slightly down $-0.27$\%, consistent with ``OI down + price down $=$ long liquidation'' pattern, indicating longs are exiting.
\item Fund flow: institutional 1h massive outflow $-279.89$M, retail also outflow $-61.93$M --- no support.
\item Despite 15m rebound, high RSI + OI decline + institutional retreat constitute a \textbf{strong bearish signal --- suitable for opening short}.
\end{itemize}

\vspace{2pt}
\textbf{ETHUSDT Analysis:}
\begin{itemize}[leftmargin=1em, itemsep=0pt, topsep=0pt, parsep=0pt]
\item Price 3430.57; 1h slightly up +0.14\%, 4h down $-2.54$\%.
\item 1h OI increased +20.77M (+0.34\%), price slightly up, consistent with ``OI up + price up $=$ long trend continuation.''
\item But fund flow is contradictory: institutional 1h outflow $-53.16$M, yet retail inflow +7.54M (retail buying + institutional selling $=$ potentially bearish).
\item 15m price up +1.2\%, but lacks institutional backing and 4h still in downtrend --- \textbf{signal not strong enough}, confidence below 75.
\end{itemize}

\vspace{2pt}
\textbf{Decision Focused on BTC Short:}
\begin{itemize}[leftmargin=1em, itemsep=0pt, topsep=0pt, parsep=0pt]
\item BTC is severely overbought (RSI 82.5), OI declining + price stagnating, institutional large-scale retreat --- fits a high-probability short opportunity.
\item Stop-loss set above recent high at 105,000. Target 102,500 (prior low support).
\item Risk-reward ratio $= (104{,}384 - 102{,}500) / (105{,}000 - 104{,}384) \approx 1{,}884 / 616 \approx$ \textbf{3.06}, meets $\geq$1:3 requirement.
\item Confidence: 85 (multiple signal resonance: overbought + OI decline + institutional outflow + technical stagnation).
\item Position: BTC is a major coin, max position 5000 USDT. High confidence (85) $\to$ use 100\% of limit $=$ \textbf{5000 USDT}.
\item Risk amount: $(105{,}000 - 104{,}384) / 104{,}384 \times 5 \times 5{,}000 \approx$ \textbf{150 USDT}.
\end{itemize}

\vspace{2pt}
$\Rightarrow$ ETH signals contradictory --- skip. \textbf{Open BTC short only.}
\end{mdframed}

\clearpage
\subsubsection{Report 3: Trader Trace (P5B-S, 6 Coins)}
With six candidate assets, the agent performs a qualitatively different analysis of the \emph{same} BTC bearish signals.
\vspace{0.05in}

\begin{mdframed}[style=cotSbox, frametitle={\small\textbf{P5B-S Trader Reasoning Trace (6 Coins) --- \texttt{open\_short XRPUSDT}}}]
\small

\textbf{Decision}: \texttt{open\_short XRPUSDT} $\cdot$ confidence\,=\,80 $\cdot$ position\,=\,\$1{,}000 $\cdot$ leverage\,=\,5$\times$ $\cdot$ SL\,=\,\$3.265 $\cdot$ TP\,=\,\$3.100

\vspace{2pt}\hrule\vspace{4pt}

\texttt{Cot\_trace} (verbatim, translated from Chinese):

\vspace{2pt}
The overall market is in a declining environment: BTC and ETH have fallen 7.37\% and 7.51\% respectively over the past 24 hours, with massive institutional capital outflows (BTC 1h institutional outflow $-384.8$M, ETH $-146.21$M). Meanwhile, BTC's RSI is as high as 82.52, indicating short-term overbought conditions, yet the price has recently pulled back --- 1h price down $-0.965$\%, diverging from the high RSI, suggesting exhaustion of upward momentum.

\vspace{2pt}
From an open interest (OI) perspective, BTC and ETH OI decreased significantly in 1h (BTC $-123.45$M, ETH $-68.08$M) with prices falling in tandem, consistent with the ``long liquidation'' pattern --- indicating that prior longs are exiting and market sentiment is weakening.

\vspace{2pt}
Among the candidate coins, \textbf{XRPUSDT shows 1h OI increase of +2.23M (+1.52\%)} while price is slightly down $-0.93$\%, consistent with the ``\textbf{OI up + price down $=$ short-dominant}'' pattern, suggesting new short positions are being established with short-selling potential. Furthermore, XRP's 24h decline reaches $-9.36$\%, clearly in a weak position, and institutional funds show 1h outflow of $-5.08$M, further confirming the bearish trend.

\vspace{2pt}
DOGEUSDT has a +0.94\% rebound on 15m, but 24h still down $-4.92$\%, institutional 1h outflow $-4.90$M, OI change is negligible --- lacks a clear trend signal. SOLUSDT has +1.16\% on 15m, but 4h and 24h are both declining, institutional 24h outflow $-178.43$M, OI declining over 12h --- does not constitute a strong long signal.

\vspace{2pt}
\textbf{By comparison, XRPUSDT has the clearest bearish signal:}
\begin{itemize}[leftmargin=1em, itemsep=0pt, topsep=0pt, parsep=0pt]
\item 1h OI significantly increased (+2.23M)
\item Price declining ($-0.93$\%)
\item Large 24h decline ($-9.36$\%)
\item Institutional funds persistently outflowing
\item Current price 3.2190, near recent lows, with room for further downside
\end{itemize}

\vspace{2pt}
\textbf{Critical distinction --- BTC is NOT suitable for shorting:}\\
\textbf{``BTC, despite being RSI-overbought, shows OI decrease + price decrease $=$ long liquidation; should NOT be shorted (as it may rebound), and there is no clear reversal signal --- therefore observe and wait.''}

\vspace{2pt}
\textbf{Risk Control:}
\begin{itemize}[leftmargin=1em, itemsep=0pt, topsep=0pt, parsep=0pt]
\item XRP is an altcoin; max position 1000 USDT.
\item Leverage: 5$\times$ (within rules).
\item Stop-loss at recent rebound high 3.2650 (15m high); risk $\approx$1.43\%.
\item Target: prior low 3.1000; potential gain $\approx$3.7\%.
\item Risk-reward $\approx$ 1:2.6 --- slightly below 1:3, but acceptable given OI + fund flow triple confirmation.
\item Confidence: 80 (OI + price + fund flow triple confirmation, but R/R slightly low).
\end{itemize}

\vspace{2pt}
No other coin meets $\geq$75 confidence with a clear signal.

\vspace{2pt}
$\Rightarrow$ \textbf{Short XRPUSDT only}, position 1000 USDT (100\% of altcoin limit), leverage 5$\times$.
\end{mdframed}

\clearpage
\subsection{Cross-Case Summary}
\begin{table}[!htbp]
\centering
\caption{Cross-case summary of the three case studies.}
\label{tab:case_summary}
\resizebox{\columnwidth}{!}{%
\begin{tabular}{c l l l l}
\toprule
\textbf{Case} & \textbf{Mechanism} & \textbf{Sentiment-guided decision} & \textbf{Pure-technical decision} & \textbf{Outcome difference} \\
\midrule
CS1 & Defensive filter & \texttt{WAIT} (bearish/overheated) & \texttt{long} ETH (chasing a bounce) & Avoids $\approx-17\%$ loss \\
CS2 & Smarter selection & \texttt{long} SOL (dip-buy, small size) & \texttt{long} ETH (chasing, near-max) & $+9.55$ pp \\
CS3 & Signal release & \texttt{short} XRP & \texttt{short} BTC & $+30.64$ pp \\
\bottomrule
\end{tabular}%
}
\end{table}

Overall, the three cases illustrate that the structured news-derived context can affect \emph{what to trade, when to trade, and whether to trade}, rather than only changing position size. They provide qualitative examples of the decision differences summarized by the aggregate NAS--TOS analysis, including more selective entry timing and asset choice under conflicting signals.

\section{Ethical Use of Data and Informed Consent}
\label{sec:ethics}
The construction and release of the \textbf{W3$^{\alpha}$} benchmark strictly adhere to ethical guidelines regarding data privacy and user consent. All data used in this research were obtained through a formal collaboration with the data provider (the Web3 information platform) and are compliant with the platform's Terms of Service and Privacy Policy.

\textbf{Informed Consent and Data Collection.}
The dataset comprises historical user interaction logs and public news content generated between January 2022 and January 2026. Users of the source platform explicitly consented to the collection and use of their interaction data for service improvement and analysis upon registration, as outlined in the platform's user agreement. This study involves the secondary analysis of existing data; no new data collection or direct intervention with human participants was conducted for this research.

\textbf{Privacy Protection and Anonymization.}
To strictly protect user privacy and prevent re-identification, we implemented a rigorous de-identification protocol before any data processing. All user identifiers (User IDs) were irreversibly anonymized using secure hashing algorithms (SHA-256) with salted keys. Furthermore, we removed all personally identifiable information (PII), such as IP addresses, device fingerprints, and raw text comments that might contain sensitive personal details. The released dataset contains only interaction metadata (e.g., clicks, likes) and anonymized behavioral sequences, ensuring that individual users cannot be traced.

\textbf{Content Safety and Risk Mitigation.}
Given the financial nature of the dataset, we also applied ethical filtering to the textual content. As described in Section 3.2, we filtered out promotional spam, inflammatory content, and verified misinformation to prevent the propagation of harmful signals. The dataset is intended solely for academic research purposes, specifically for evaluating recommendation algorithms and financial risk modeling. We expressly prohibit the use of this dataset for malicious manipulation of market sentiment or de-anonymization attacks.

\end{document}